\documentclass[12pt]{article}
\usepackage[margin=1in]{geometry}
\usepackage[T1]{fontenc}
\usepackage[utf8]{inputenc}
\usepackage{lmodern}
\usepackage{setspace}
\usepackage{amsmath,amssymb,amsthm}
\usepackage{enumitem}
\usepackage{natbib}
\usepackage{tikz}
\usetikzlibrary{arrows.meta,decorations.pathreplacing,fit,positioning}
\usepackage{xcolor}

\definecolor{urlcolor}{rgb}{0,.145,.698}
\definecolor{linkcolor}{rgb}{0,.145,.698}
\definecolor{citecolor}{rgb}{0,.145,.698}

\usepackage{hyperref}
\hypersetup{
      breaklinks=true,  
      colorlinks=true,
      urlcolor=urlcolor,
      linkcolor=linkcolor,
      citecolor=citecolor,
      }

\newtheorem{lemma}{Lemma}

\newtheorem{proposition}{Proposition}
\newtheorem{corollary}{Corollary}

\hypersetup{hypertexnames=false}
\usepackage{booktabs,array}
\usepackage{float}
\usepackage{microtype}
\usepackage{mdframed}
\usepackage{authblk}
\newtheorem{example}{Example}
\mdfdefinestyle{resultbox}{linewidth=0.8pt,linecolor=black,
  innerleftmargin=8pt,innerrightmargin=8pt,innertopmargin=0pt,
  innerbottommargin=8pt,skipabove=8pt,skipbelow=8pt,nobreak=true}
\surroundwithmdframed[style=resultbox]{lemma}
\surroundwithmdframed[style=resultbox]{proposition}
\surroundwithmdframed[style=resultbox]{corollary}
\surroundwithmdframed[style=resultbox]{example}
\setlist[itemize]{leftmargin=*,topsep=3pt,itemsep=1pt}
\setlist[enumerate]{leftmargin=*,topsep=3pt,itemsep=1pt}
\let\small\normalsize
\title{\bfseries {Optimal Bandwagons:\\[3pt]
Consensus Building with Public Pressure}\thanks{\noindent I am grateful to Charles Angelucci, Yifan Dai, Stefano DellaVigna, Ben Enke, Drew Fudenberg, Eric Gao, Bob Gibbons, Daniel Luo, Ulrike Malmendier, Stephen Morris, Pedro Sant'Anna, Peyman Shahidi, Jean Tirole, Lise Vesterlund and Alex Wolitzky, as well as seminar participants at MIT, for helpful comments and discussions. \href{https://refine.ink}{\texttt{Refine.ink}} was used to proofread the paper for consistency and clarity.}}

\author[ ]{Josephine Auer\thanks{\noindent
E-mail: \texttt{joauer@mit.edu}
}}
\affil[ ]{MIT}

\date{\today}
\begin{document}

\maketitle
\vspace{-2.5em}
\begin{abstract}
I study how a sponsor seeking implementation should organise evidence access and voting order when unanimity is required and voters care about public evaluation. Public pressure has two opposing effects. First, it can make a favourable investigator persuasive, increasing implementation relative to the best one-investigator sequence without pressure. Second, it can eliminate a later investigation on which an earlier endorsement relies, making simultaneous investigation optimal. In larger committees, when every endorsement generates sufficiently strong pressure, all scrutiny must precede the first public endorsement. Under symmetry, procedure design reduces to choosing the size of this initial assessment block. Even a sponsor who values only implementation may therefore optimally complete independent scrutiny before building visible consensus.
\end{abstract}


\newpage
\section{Introduction}

A central rationale for committees is that combining independent assessments can improve collective decisions \citep{condorcet1785}. Yet the value of a committee depends not only on whose information it aggregates, but also on how consensus is organised. Who scrutinises a proposal, when members express their views and who observes those views can shape both the evidence brought to bear and the agreement ultimately reached. This paper asks: \textit{how should organisations assign scrutiny and sequence decisions when publicly observed support changes both agreement and the evidence supporting it?}

Many committee decisions are made before an audience: members' votes or recommendations are observed by colleagues, stakeholders or the wider public. Such visibility can make dissent professionally or socially consequential. In classic experiments, subjects often conformed to an incorrect group judgement on an unambiguous task \citep{asch1951group}, and a modern replication finds that conformity persists when accuracy is rewarded and extends to political opinions \citep{franzen2023power}. Similar forces appear in committee deliberation, where greater FOMC publicity reduced expressed dissent and generated both discipline and conformity \citep{meade2008publicity,hansen2018transparency}.

Visibility becomes especially consequential when assessment itself is costly. In pharmaceutical R\&D, project termination is often perceived as failure even when rejecting a weak project is the correct decision \citep{peck2015terminate}, and portfolio practitioners report reluctance to challenge authority and fear of social punishment for less favourable assessments \citep{bieske2023portfolio}. Pressure to agree can therefore affect both the recommendation a reviewer makes and whether she examines the evidence behind it.

Organisations can respond through two linked design choices. \textit{Evidence access} determines who receives the material needed to scrutinise a proposal, whereas \textit{decision timing} determines whether assessments are made before or after earlier positions become visible. Medicare illustrates the first choice: it channels industry proposals through a committee of practising physicians, choosing an informational intermediary whose expertise and interests shape the evidence used in pricing \citep{chan2019industry}. Timing then determines whether the resulting assessments remain independent. At GlaxoSmithKline, for example, experts submit individual judgements before seeing their colleagues' views \citep{dallow2018elicitation}, while FDA guidance recommends simultaneous advisory-committee voting and warns that a public audience may amplify momentum from preceding votes \citep[pp.~4--6]{fda2008voting}. Together, access and timing determine whose scrutiny enters a decision and whether it remains insulated from earlier support.\footnote{Similar procedural choices arise in infrastructure review. Interstate natural-gas pipelines require certification from the Federal Energy Regulatory Commission alongside permits from other federal and state authorities, creating multiple publicly organised review stages \citep{gao2013pipeline}.}

The FDA's 2016 review of eteplirsen, a treatment for Duchenne muscular dystrophy, shows why these choices interact \citep[pp.~30, 63]{fda2016eteplirsen}. FDA official Janet Woodcock defended approval despite uncertainty about the drug's benefit, pointing to the trials required to confirm that benefit later. Her colleague Ellis Unger questioned this safeguard: once patients regarded the drug as effective, withdrawing it would be difficult even if its benefit remained unverified. The credibility of later scrutiny was therefore central to the case for approving immediately. More generally, a reviewer who expects a colleague to examine a proposal later may become less willing to approve when visible support will make that colleague dispense with further assessment.\footnote{The concern in the eteplirsen review was whether a drug could be withdrawn after approval. In my model, it is whether another reviewer will investigate before implementation. Both involve approving now on the strength of review expected to follow.}

I study public-evaluation tensions in a model of consensus building. A sponsor seeks unanimous consent for a project of uncertain common quality and commits to who may examine the evidence and when members vote. In the leading interpretation, the sponsor is a project advocate and the members are reviewers whose consent is required for the project to proceed. Members have heterogeneous stakes and, when given access to evidence, decide whether to pay for a private, noisy signal before voting. They also care about having their votes judged correct by an audience, which could be comprised of colleagues, investors, affected stakeholders or the wider public. The audience observes endorsements, but not the investigation behind them.

An endorsement changes both beliefs and incentives. In particular, it makes the audience more optimistic, raising the public cost of a subsequent rejection. This can persuade a reluctant follower, but it can also make her approve without investigating. Because project quality is common but uncertain and implementation requires unanimous consent, an earlier reviewer may rely on that later scrutiny. She therefore becomes more demanding when pressure is expected to replace investigation with acquiescence. The same endorsement that helps build consensus can therefore undermine the evidence supporting it.

The two-member committee is the simplest environment in which an endorsement can both recruit a follower and displace scrutiny. I use the two-member case to characterise every feasible deterministic procedure, including both sequential orders, simultaneous decisions and credible continuations after a refusal to investigate. I then study an arbitrary finite committee, where the sponsor must also decide how to order a larger sequence of endorsements and how many assessments to protect from earlier support. Across both settings, public pressure has two opposing effects on procedure choice.

First, public pressure can enable a better cascade, a sequence in which one member investigates and the others approve without evidence after her informed endorsement. The sponsor faces a trade-off over who should investigate: a favourable reviewer approves more often, but a sceptical reviewer's endorsement carries more weight. Without pressure, the sponsor may therefore need the sceptical member to investigate first. Pressure can instead make her willing to follow the favourable member's informed approval. Proposition~\ref{prop:new-cascade} gives necessary and sufficient conditions under which changing the cascade leader raises implementation probability while preserving the leader's incentive to acquire evidence. In larger committees, Proposition~\ref{prop:larger-cascade} characterises which member can lead and how the remaining members must be ordered. When prescribed approvals themselves generate public pressure, early followers can generate the visible support needed to persuade more reluctant members.

Second, sufficiently strong public pressure can make simultaneous scrutiny strictly preferable to every sequential procedure. When an investigator relies on a later member to screen out bad projects, pressure may remove that investigation and make the first member require stronger evidence to approve. Simultaneous decisions protect both assessments by preventing either endorsement from influencing the other reviewer beforehand. Proposition~\ref{prop:public-screening} reduces the sponsor's choice under sufficiently strong pressure to the best cascade versus simultaneous scrutiny. In a tractable case, explicit cost thresholds select simultaneous scrutiny at low costs, one investigation at intermediate costs and no implementation at high costs.

The pressure-induced loss of later scrutiny yields a structural characterisation for any finite committee. When each endorsement generates sufficiently strong pressure, Proposition~\ref{prop:frontload-scrutiny} shows that every investigation must occur in the first round. Under symmetry, Proposition~\ref{prop:optimal-protected-block} shows that every positive-implementation procedure is therefore outcome-equivalent to a simultaneous block of investigators followed by uninformed approvals. This reduces the sponsor's otherwise complex procedure-design problem to choosing how many assessments to protect before visible consensus formation begins. Public pressure thus creates an endogenous separation between information production and consensus formation.

These procedure rankings have distinct implications for material outcomes. Under Proposition~\ref{prop:new-cascade}'s common signal technology and nested cutoffs, a better cascade raises implementation in both states, admitting more good projects but also more bad ones. Simultaneous scrutiny can instead improve project selection relative to a cascade, although it requires investigations that a sequential route would sometimes avoid after an early rejection. This highlights the distinction between the sponsor’s objective and the procedure’s material consequences: she values implementation, while those consequences also depend on project selection and investigation costs.

Both headline effects also arise with a Bayesian audience. Under strict monotone likelihood ratios, an informative endorsement is good news, so Bayesian updating can itself create pressure to agree. Proposition~\ref{prop:bayesian-audience} establishes the resulting better-cascade and simultaneous-scrutiny effects in the two-member model. The fixed rule becomes behaviourally substantive when the audience overlooks the incentives and evidence access generating an endorsement or treats dependent approvals as independent. In larger committees, these forms of neglect can change both the order of a cascade and its best leader.

\subsection{Related literature}\label{sec:related-literature}

The paper brings together the organisational design of consensus building and public-evaluation concerns. The closest starting point is \citet{caillaud2007consensus}, henceforth CT, in which a sponsor controls access to costly information to secure unanimous consent. In my model, investigation instead yields noisy evidence about a common state, allowing one member to rely on another’s scrutiny. Public evaluation changes both the support an endorsement can generate and whether the evidence supporting it is produced. This interaction creates the paper's central procedural trade-off.

More broadly, organisational design can shape information acquisition through authority and communication \citep{aghion1997formal,dessein2002authority,rantakari2025simon}, and can limit access or discretion to curb costly influence over decisions \citep{milgrom1988economic,powell2015influence}. I instead hold decision rights and the unanimity rule fixed, and let the sponsor control evidence access and decision timing. Together, these choices determine whether social influence displaces scrutiny.

The paper also relates to work on persuasion and agreement through research control, information design and adoption rules \citep{henry2019research,bardhi2018modes,bonatti2016politics}. I take the proposal and signal technology as given and retain unanimity as the aggregation rule. Visible endorsements then link persuasion to investigation: securing one member's support can change whether another acquires the evidence on which agreement rests.

Evidence from expert committees motivates the paper's focus on transparency, expertise and procedure. \citet{chan2019industry} show how Medicare draws information from interested experts and document that committee affiliation affects both recommendations and the evidence supplied. \citet{hansen2018transparency} find that greater FOMC transparency changed deliberation through both discipline and conformity. FDA voting protocols likewise affect information exchange \citep{markou2026information}. My analysis identifies a common procedural margin across these settings: visibility changes whether costly assessment occurs, so the organisation of transparency and voting also governs the production of scrutiny.

The public-evaluation payoff in my model connects the paper to theories of conformity and public expression. In \citet{bernheim1994conformity}, visible actions affect how observers assess an individual's preferences, while \citet{orzach2025conformity} studies how such concerns evolve as observed actions reshape the prevailing social norm. Related models examine self-censorship, political correctness and preference falsification \citep{loury1994selfcensorship,morris2001political,braghieri2024political}. \citet{swank2023audiences} instead link reputational concerns to costly information acquisition within committees. My setting combines these margins: members want their votes to be judged correct about the project's state, so visible support can make immediate agreement more attractive than acquiring further evidence. Public evaluation therefore affects both what members say and whether they investigate.

Experimental and organisational evidence supports this conformity motive. \citet{asch1951group} and \citet{franzen2023power} show that visible group judgements can move individual responses even on objective tasks, while \citet{westphal2005pluralistic} document how pluralistic ignorance can mute dissent in corporate boards. I model the resulting public-evaluation payoff as a primitive, following applied work that uses social pressure or audience rewards to study behaviour and institutional design \citep{dellavigna2012testing,bursztyn_norms_2020,dessein2025test}. This reduced form isolates how the prevailing public assessment interacts with evidence acquisition and voting order.

Earlier actions can also influence decisions through material beliefs, as in informational herding \citep{banerjee1992herd,bikhchandani1992cascades}. Public evaluation adds a separate payoff channel: an endorsement changes how agreement and dissent are judged even when a member's material belief is held fixed. Evidence that observers incompletely adjust for tastes, incentives and selection motivates the baseline fixed-accuracy rule \citep{gagnonbartsch2026inference,park2023disclosure,enke2020see}. This rule is related to the coarse action interpretation in \citet{guarino2013coarse}, although it does not require perceived action frequencies to be correct in the aggregate.

In larger committees, the audience may also treat correlated endorsements as independent evidence, a form of correlation neglect studied by \citet{eyster2010naive} and documented by \citet{enke2019correlation} and \citet{grebe2008cascade}. Members remain Bayesian throughout, while the audience's inference affects the public payoffs they anticipate. Both headline mechanisms arise under Bayesian audience inference. When prescribed rubber stamps are counted as fresh evidence, correlation neglect combines with incentive neglect to create additional ordering effects.

Section~\ref{sec:model} sets out the model. Section~\ref{sec:benchmark} gives the benchmark comparisons, and Section~\ref{sec:public-evaluation} uses the two-member case to isolate the two mechanisms and characterise procedure choice. Section~\ref{sec:third-voter} studies arbitrary finite committees, characterising larger cascades and the separation between scrutiny and consensus formation under strong pressure. Proofs are collected in the Appendix, with further comparisons of investigation incentives and decision order in the Supplementary Appendix.

\section{Model}\label{sec:model}

\subsection{Evidence, procedures and equilibrium}\label{sec:equilibrium}

I begin with two members, $i\in\{1,2\}$, which permits a complete comparison of evidence access and decision timing. Section~\ref{sec:third-voter} then allows any finite number of members. Let $j\ne i$ denote the other member. Project quality is $\theta\in\{H,L\}$ and the common prior is $\Pr(H)=\mu_0\in(0,1)$. Implementation gives member $i$ payoff $G+a_i$ in $H$ and $-L+a_i$ in $L$, where $G,L>0$ and the known stake satisfies $-G<a_i<L$.\footnote{The committed procedure may depend on realised member stakes. An institution choosing a common procedure before committee composition or members' stakes are known would instead maximise expected implementation over their distribution.} Rejection gives zero. At belief $\mu$, the expected material payoff from implementation is
\[
w_i(\mu)=\mu(G+a_i)-(1-\mu)(L-a_i).
\]
When offered access to evidence by the sponsor, member $i$ can investigate at cost $c>0$, obtaining a private signal $x_i$ with density $f_i^\theta$. Signals are independent conditional on quality. For each member, the two state densities are positive almost everywhere on a common support and satisfy the strict monotone likelihood ratio property (MLR): $f_i^H(x)/f_i^L(x)$ is strictly increasing in $x$. Observing $x$ at belief $\mu$ gives the private posterior
\[
\pi_i(x;\mu)=\frac{\mu f_i^H(x)}{\mu f_i^H(x)+(1-\mu)f_i^L(x)}.
\]
Investigation leaves uncertainty about quality, allowing an informed member to value another's scrutiny. Likelihood ratios may also be bounded, so some beliefs imply approval or rejection regardless of the signal.

Implementation requires both approvals: an early approval permits the project to proceed only with the remaining member's consent. This unanimity rule captures settings in which every designated reviewer has veto power. Each vote is pivotal when every other member approves, making subsequent scrutiny relevant to an earlier approval. Unanimity therefore isolates this reliance channel without introducing the alternative winning coalitions generated by lower voting thresholds.

The sponsor has no private information and receives a payoff normalised to one if the project is implemented and zero otherwise.\footnote{An objective increasing in the number of approvals would preserve the sponsor's interest in recruiting support, although it could change the ranking of procedures.} She publicly commits to a deterministic procedure $\mathcal P$ specifying who acts first or whether both act simultaneously, evidence access when each member is approached, and continuation after each observed committee history. These histories record investigation decisions and votes, but not private signals. Each member can investigate and vote at most once. There are no additional messages about evidence.\footnote{Allowing communication would introduce another design choice. \citet[Section~III.D]{caillaud2007consensus} note that imperfect learning can give an investigator an incentive to share evidence and seek another member’s scrutiny. I focus on evidence access and voting order when such exchanges are unavailable.}

Within each round, play proceeds as follows: members offered evidence choose whether to pay $c$ and observe their signal, after which all members approached in that round approve or reject. When acting simultaneously, neither member observes the other's investigation decision or vote before choosing her own actions. At the end of the round, completed actions are revealed to the sponsor and committee. A rejection ends the process, and two approvals implement the project. If only the first member has voted and approved, the sponsor follows the committed continuation. She therefore controls access and timing, while members choose whether to use that access and how to vote.

The sponsor's procedure must satisfy a no-abandonment requirement. At any nonterminal history where a member refuses to investigate but approves, the prescribed procedure must continue whenever some continuation can still implement with positive probability. The sponsor may select any viable access arrangement ex ante, including one that does not maximise implementation conditional on that history, but cannot commit to stopping while one exists. The same restriction applies recursively after any later refusal. This captures review processes in which a mandate requires continued consideration while allowing the sponsor to determine ex ante how the remaining review will be organised. It matters because a member may prefer to leave investigation to those who remain.

For each procedure, I consider pure-strategy perfect Bayesian equilibria of the induced committee game. Strategies are optimal at every information set, including after refusals, and beliefs follow Bayes' rule at histories reached with positive probability. An observed uninformed deviation leaves members' beliefs about quality unchanged, in the spirit of ``no signalling what you don't know'' \citep{fudenberg1991perfect}: a member has no private quality information before investigating. Following a zero-probability informed approval, continuation beliefs are unrestricted but continuation behaviour must be optimal. Indifferent members follow a recommendation to investigate and vote to approve.

A route is \textit{feasible} if a procedure and supporting equilibrium induce it while satisfying no-abandonment. The sponsor chooses the feasible procedure--equilibrium pair with the highest implementation probability, so equilibrium selection is in her favour. Appendix~\ref{app:attainment} establishes existence of a maximising pair under the main fixed-$q$ specification and in the benchmark without public-evaluation concerns. If implementation is impossible, the sponsor’s value is zero. Optimality throughout is within this deterministic procedure class, which isolates how evidence access and timing organise scrutiny when evidence remains private.

\subsection{Public evaluation}\label{sec:audience-beliefs}\label{sec:public-timing}

The audience knows the procedure and all primitives, including the rules governing evidence access. As play unfolds, it observes who votes, how and when. Let \(h\) denote the resulting public history before the current member votes. The audience does not observe investigation decisions, private signals or access changes triggered by a hidden refusal. In pharmaceutical review, this audience could consist of colleagues outside the committee who see recommendations but not the work behind them. Voting members remain Bayesian and anticipate how the audience evaluates their votes.

At the start of a round, let $\nu(h)=\Pr(H\mid h)$ be the audience's assessment of quality at that point. Approval earns member $i$ public payoff $\kappa_i\nu(h)$ and rejection earns $\kappa_i[1-\nu(h)]$, where $\kappa_i\ge0$ measures the strength of her concern for public evaluation. Subtracting the rejection payoff gives the public incentive to approve at history $h$:
\begin{equation}\label{eq:beta}
\beta_i(h)=\kappa_i[2\nu(h)-1],
\end{equation}
whether or not implementation follows. These payoffs have a simple correctness-evaluation interpretation: approval is correct in state $H$ and rejection in state $L$, so the audience perceives them as correct with probabilities $\nu(h)$ and $1-\nu(h)$, respectively. A member therefore wants her vote to agree with the action the audience currently regards as correct.

I take this evaluation payoff as a primitive. Reputational theories of conformity make visible actions valuable because they shape how observers assess the decision maker \citep{bernheim1994conformity,orzach2025conformity}. Applied work likewise uses reduced-form social pressure or audience rewards to study behaviour and institutional design \citep{dellavigna2012testing,bursztyn_norms_2020,dessein2025test}. The specification here makes the relevant audience judgement explicit---whether the vote is correct---and isolates how that judgement interacts with evidence acquisition and voting order.

Evaluation uses the public belief \textit{before} the round, capturing the immediate social cost of dissent from the prevailing assessment. This timing is motivated, for example, by pharmaceutical practitioners' reported fear of social punishment for expressing less favourable views \citep{bieske2023portfolio}: a reviewer who recommends terminating a project that colleagues support may incur this cost even if subsequent evidence vindicates her judgement. Her own vote and simultaneous votes therefore do not change the assessment used to evaluate that decision. Votes do, however, shape the evaluation of later members, and every member anticipates these effects.\footnote{Evaluation at the time of voting captures the immediate social consequences of dissent documented in the motivating settings. When contemporaneous evaluation is sufficiently important relative to later reassessment, the same public-pressure mechanism remains operative, although subsequent evaluation may shift voting cutoffs and procedure rankings.}

The main specification assigns endorsements fixed perceived accuracy $q\in(1/2,1)$:
\[
\widehat{\Pr}(+\mid H)=\widehat{\Pr}(-\mid L)=q.
\]
The fixed-$q$ rule preserves the direction of Bayesian updating after an informative endorsement. That is, under strict MLR, an upper-tail approval is more likely in state $H$ than in state $L$, so a Bayesian audience would also become more optimistic. The specification therefore simply replaces the endogenous size of this update with the tractable cue $q$. It acquires behavioural content when the audience applies that cue without adjusting for the member's stakes, evidence access or equilibrium strategy, even when approval is a prescribed rubber stamp. This form of selection and incentive neglect is consistent with evidence that observers incompletely adjust for the process generating an action \citep{gagnonbartsch2026inference,park2023disclosure,enke2020see}. Thus, if $h_k$ denotes a public history with $k$ preceding approvals, the audience's assessment and member $i$'s resulting public incentive are
\begin{equation}\label{eq:naive}
\widehat\nu(h_k)=\frac{\mu_0q^k}{\mu_0q^k+(1-\mu_0)(1-q)^k},
\qquad \beta_i^k:=\beta_i(h_k)=\kappa_i[2\widehat\nu(h_k)-1].
\end{equation}
With two members, at most one approval precedes the current vote, so dependence across multiple endorsements does not arise. The fixed-$q$ rule can still differ from Bayesian inference by assigning value to a prescribed rubber stamp or changing the size of the update after informed approval. Section~\ref{sec:bayesian-audience} therefore verifies the two headline effects separately under Bayesian updating and identifies the additional rankings that disappear. Larger committees introduce a further margin because several preceding approvals may reflect the same evidence or incentives. Section~\ref{sec:third-voter} isolates the resulting amplification from incentive and correlation neglect.

At the neutral prior $\mu_0=1/2$, the first or simultaneous voter faces $\beta_i^0=0$, while a second voter faces $\beta_i^1=\kappa_i(2q-1)\ge0$. More generally, a prior below one half creates initial pressure to reject, whereas a prior above one half creates initial pressure to approve. In either case, each endorsement raises $\widehat\nu(h_k)$ and hence $\beta_i^k$. The main economic comparisons use the neutral prior to isolate pressure created by an endorsement, although the feasibility characterisation allows any interior prior. Supplemental Appendix~\ref{supp:nearby-priors} checks persistence of the two effects when the common prior moves away from $1/2$. Setting all $\kappa_i=0$ gives the benchmark without public-evaluation concerns.

\subsection{Approval and investigation}\label{sec:incentives}

A member's approval payoff depends on the scrutiny still required for implementation. Consider a candidate rule under which $j$ investigates and approves when $x_j\ge s$. The voting condition below explains why optimal approval takes this cutoff form. Write $\rho_j^\theta(s)=\Pr(x_j\ge s\mid\theta)$ and define $i$'s expected material payoff from approving as
\begin{equation}\label{eq:informed}
V_i(\mu;s)=\mu\rho_j^H(s)(G+a_i)-(1-\mu)\rho_j^L(s)(L-a_i),
\end{equation}
using $s=-\infty$ for certain approval (including an approval already obtained) and $s=+\infty$ for certain rejection or stopping. Then $V_i(\mu;-\infty)=w_i(\mu)$. 

After investigating at belief $\mu$, member $i$ approves exactly when
\begin{equation}\label{eq:si-voting-ic}\tag{$\mathrm{IC}_{\mathrm A}$}
V_i(\pi_i(x_i;\mu);s)+\beta_i\ge0.
\end{equation}
The left side increases with the private posterior whenever approval can implement, and strict MLR makes that posterior increase with the signal. Optimal voting therefore takes the cutoff form introduced above, including always approving or rejecting.\footnote{\onehalfspacing Cutoffs describe rules up to probability-zero signals. Strict MLR allows jumps, so the optimal rule can be $x_i>t_i$ rather than $x_i\ge t_i$. At the cutoff, the member chooses the optimal vote, approving at indifference. This probability-zero event does not affect expected payoffs.} For a final voter the posterior threshold is $(L-a_i-\beta_i)/(G+L)$: pressure makes weaker evidence sufficient for approval.

Before investigating, the member compares acquiring evidence with both uninformed actions. Let $s$ be the continuation after investigation and approval, and $s^0$ the continuation after refusal and approval. A prescribed rubber stamp requires
\begin{equation}\label{eq:si-uninformed-voting-ic}\tag{$\mathrm{IC}_{\mathrm{RS}}$}
V_i(\mu;s^0)+\beta_i\ge0,
\end{equation}
while investigation instead requires
\begin{equation}\label{eq:siic}\tag{$\mathrm{IC}_{\mathrm I}$}
\begin{aligned}
&\mathbb E_\mu[(V_i(\pi_i(x_i;\mu);s)+\beta_i)_+]-c
\ge\max\{V_i(\mu;s^0)+\beta_i,0\},
\end{aligned}
\end{equation}
where $z_+=\max\{z,0\}$. Evidence can be withheld from prescribed rubber stampers, removing an acquisition deviation without changing their approval payoff. For an investigator, the continuation after refusal depends on timing. A first sequential voter's refusal is observed and may lead to a different continuation, whereas a simultaneous refusal is unobserved before the other member acts, giving $s^0=s$. A final voter already has the other approval, so $s=s^0=-\infty$.

Increasing $\beta_i$ with material beliefs and continuations fixed makes investigation weakly more attractive than rejection, but weakly less attractive than immediate approval. Rubber stamping receives the extra public payoff for certain, whereas investigation receives it only when the signal leads to approval. Appendix~\ref{app:voting-incentives} proves these comparisons and the cutoff rule. They apply to any pre-round public belief and extend to larger committees using the probability of obtaining all remaining approvals. Equilibrium still requires those continuations to be supported by the other members' incentives.

\section{Benchmark without public-evaluation concerns}\label{sec:benchmark}

Two benchmark comparisons explain why public pressure can help or hinder consensus. A favourable investigator approves more often, but her endorsement is less persuasive. A second investigator can block implementation, but her scrutiny can also make the first member willing to approve. This section establishes both comparisons. Section~\ref{sec:public-evaluation} then characterises the sponsor's optimal procedure choice with and without public-evaluation concerns.

\subsection{Who can lead a cascade?}\label{sec:final-voter}

Set $\kappa_1=\kappa_2=0$. When informed approval implements, member $i$ approves if her posterior is at least
\[
r_i=\frac{L-a_i}{G+L}.
\]
Write \(t_i\) for the corresponding signal cutoff at prior \(\mu_0\), so that member \(i\) approves when \(\pi_i(x_i;\mu_0)\ge r_i\). Define her investigation payoff and approval probability by
\begin{equation}\label{eq:finalic}
I_i(\mu)=\mathbb E_\mu[(w_i(\pi_i(x_i;\mu)))_+]-c,
\qquad Q_i=\mu_0\rho_i^H(t_i)+(1-\mu_0)\rho_i^L(t_i).
\end{equation}
A final voter investigates if $I_i(\mu)\ge\max\{w_i(\mu),0\}$, beating both uninformed choices. Information is most valuable near indifference between approval and rejection. Its cost can make immediate rejection or approval optimal at more extreme beliefs.

After a positive-probability informed approval at cutoff $s$, the other member's posterior is
\begin{equation}\label{eq:update}
\mu_i^+(s)=\frac{\mu_0\rho_i^H(s)}{\mu_0\rho_i^H(s)+(1-\mu_0)\rho_i^L(s)}.
\end{equation}
An interior cutoff approval is good news under MLR, since $\rho_i^H(s)>\rho_i^L(s)$. A prescribed uninformed approval instead conveys no new evidence to members.

Call the route in which $i$ investigates first and $j$ approves without evidence after informed approval a \textit{cascade}. The following comparison holds whenever the required investigations and approvals can be sustained.

\begin{lemma}[The cascade leader]\label{prop:cascade-order}
Suppose members have a common signal technology, $a_1\ge a_2$, and positive cascade approval probabilities. Member 1 approves weakly more often, $Q_1\ge Q_2$, but member 2's endorsement is weakly more persuasive, $\mu_2^+(t_2)\ge\mu_1^+(t_1)$. Member 1 always accepts member 2's informed endorsement. Whenever the cascade through member 1 is feasible, it is optimal among cascades.
\end{lemma}\nopagebreak[4]
\noindent\textit{Proof:} see Appendix~\ref{app:benchmark}.

A favourable member needs less evidence to approve, so her endorsement is available more often but is less reassuring. The sponsor prefers her as investigator only if the sceptical follower accepts that endorsement and the investigator is willing to acquire the evidence. These are separate requirements. Public pressure will change the follower's willingness to agree and the continuation available if the investigator refuses.

\subsection{Why scrutiny can support agreement}\label{sec:screening-benchmark}

When both members investigate, implementation requires both signals to lead to approval. Write $(\tilde t_i,\tilde t_j)$ for their cutoffs. Conditional independence gives the ex ante implementation probability
\[
Q_{ij}=\mu_0\rho_i^H(\tilde t_i)\rho_j^H(\tilde t_j)
 +(1-\mu_0)\rho_i^L(\tilde t_i)\rho_j^L(\tilde t_j).
\]
Each cutoff must be optimal given the other's screening rule. Under either sequential order or simultaneous voting, the pair therefore satisfies
\begin{equation}\label{eq:joint-cutoffs}
x_i\ge\tilde t_i\quad\Longleftrightarrow\quad
V_i(\pi_i(x_i;\mu_0);\tilde t_j)\ge0,
\qquad i\ne j.
\end{equation}
The voting condition is the same across these timings because unanimity makes each member's vote consequential only when the other approves. That is, a second voter learns from an approval already observed, while a first or simultaneous voter accounts for the other member's screening when assessing whether to approve. For a fixed rule of the other member, both calculations give the condition in \eqref{eq:joint-cutoffs}. Investigation incentives can nevertheless differ: timing changes what a member knows before paying for evidence and the continuation she faces after refusing.

For positive implementation probability, rearranging \eqref{eq:joint-cutoffs} gives the posterior threshold for approval:
\begin{equation}\label{eq:screening}
\pi_i(x_i;\mu_0)\ge
\frac{\rho_j^L(\tilde t_j)(L-a_i)}
{\rho_j^H(\tilde t_j)(G+a_i)+\rho_j^L(\tilde t_j)(L-a_i)}.
\end{equation}
This posterior threshold is weakly below $r_i$, and strictly below when the other member's approval is informative. Hence $\tilde t_i\le t_i$: informative scrutiny filters out bad projects more often than good ones, making weaker evidence acceptable.\footnote{Under strict MLR, approval is informative whenever approval and rejection both occur with positive probability. However, a strictly lower posterior threshold need not imply a strictly lower signal cutoff if the posterior jumps across both thresholds.}

Adding \(j\)'s investigation changes implementation probability by \(Q_{ij}-Q_i\): screening can allow \(i\) to approve on weaker evidence, but \(j\) may block the project. Cancelling the events on which both routes implement gives
\begin{equation}\label{eq:implementation-decomposition}
\begin{aligned}
Q_{ij}-Q_i
={}&
\underbrace{\Pr(\tilde t_i\le x_i<t_i,\ x_j\ge\tilde t_j)}_{\text{implementations enabled by weaker evidence for }i}
-
\quad
\underbrace{\Pr(x_i\ge t_i,\ x_j<\tilde t_j)}_{\text{implementations blocked by }j}.
\end{aligned}
\end{equation}
When both routes are feasible, two investigations give the sponsor a higher implementation probability exactly when the first term exceeds the second. A second investigation can therefore support agreement as well as prevent it. Removing scrutiny need not help the sponsor: the first member anticipates its loss and becomes stricter. Appendix~\ref{app:benchmark} establishes the comparisons in this section. The illustration in Section~\ref{sec:example} shows that two investigations can outperform every one-investigator procedure even without public-evaluation concerns.

\section{Public pressure and procedure choice}\label{sec:public-evaluation}

The benchmark identifies a persuasion problem and a reason to preserve scrutiny. Public pressure changes both: it can make a sceptical follower accept an endorsement, but can also remove an investigation on which an earlier approval relies. I establish these two effects first, then collect the complete feasibility and optimal-procedure characterisation.

Both effects require a willing investigator. Let $D_i$ and $D_i^P$ denote the first investigator's best uninformed payoff under the sponsor's preferred feasible refusal continuation, respectively without and with public-evaluation concerns. After $i$ refuses and approves, $j$ retains material belief $\mu_0$ but faces public incentive $\beta_j^1$. The sponsor chooses a continuation that $j$ will follow, making refusal as unattractive as possible while respecting no-abandonment. Appendix~\ref{app:continuations} constructs this finite menu. The first investigator must prefer acquiring evidence to the resulting refusal option.

\subsection{Public pressure can enable a better cascade}\label{sec:better-cascade}

The better-cascade problem is a choice over whose informed support to obtain first. Suppose the sponsor would like a favourable member to investigate, but her endorsement cannot persuade the sceptical follower. At the neutral prior the first investigator faces no public incentive, so pressure leaves her cascade cutoff unchanged. It can instead make her endorsement acceptable to the follower. Let $t_i$ and $Q_i$ denote the benchmark sole-investigator cutoff and implementation probability at $\mu_0=1/2$. Bayes' rule gives the posterior after her informed approval as
\[
\mu_i^+(t_i)=\frac{\rho_i^H(t_i)}{\rho_i^H(t_i)+\rho_i^L(t_i)}
\]
The following proposition identifies when introducing public pressure both persuades the follower and sustains the favourable member's investigation.

\begin{proposition}[Public pressure enables a better cascade]\label{prop:new-cascade}
Suppose $\mu_0=1/2$, members share a signal technology, $a_1>a_2$, and
\[
Q_2>0,\qquad
 w_2(\mu_1^+)<0,
\qquad I_2(1/2)\ge D_2.
\]
Without public-evaluation concerns, only the cascade through member 2 is feasible. Relative to this benchmark, introducing fixed-$q$ public pressure strictly increases the best cascade's implementation probability if and only if
\begin{equation}\label{eq:better-cascade-conditions}
\kappa_2(2q-1)\ge -w_2(\mu_1^+),
\qquad I_1(1/2)\ge D_1^P.
\end{equation}
The favourable-first cascade is then feasible and implements with probability $Q_1>Q_2$.
\end{proposition}\nopagebreak[4]
\noindent\textit{Proof:} see Appendix~\ref{app:better-cascade}.

The first inequality in \eqref{eq:better-cascade-conditions} separates persuasion from information. The endorsement leaves the sceptical member with a negative material payoff from approval, but the audience now regards agreement as more likely to be correct. The resulting public payoff can therefore secure her consent without changing her private assessment. In regulatory review, this allows an advocate to seek informed support first from a reviewer more willing to endorse the proposal, then use its visibility to persuade a more reluctant reviewer without eliciting another independent assessment. Public pressure broadens the coalition supporting the project without broadening its evidentiary basis.

The second inequality in \eqref{eq:better-cascade-conditions} ensures that the original evidence is acquired, since pressure also changes what the follower would do after the leader refuses. The leader’s on-path investigation payoff remains unchanged, but pressure alters the continuation following refusal and hence her refusal payoff \(D_1^P\). Making the follower easier to persuade therefore need not make the leader more willing to investigate. The following example satisfies both conditions: pressure allows the favourable member to lead, increasing the best cascade's implementation probability.

\begin{example}[Changing the cascade leader]\label{ex:better-cascade}
Let $\mu_0=1/2$, $G=1$, $L=3/2$, $c=1/50$, $(a_1,a_2)=(0,-3/5)$, and
\begin{equation}\label{eq:linear-signals}
f^H(x)=\frac{1+x}{2},\qquad f^L(x)=\frac{1-x}{2},\qquad x\in[-1,1].
\end{equation}
Without public-evaluation concerns, only the cascade through member 2 is feasible, giving $Q_2=0.16$. With $q=3/4$ and $\kappa_2=6$, the favourable-first cascade is feasible and gives $Q_1=0.40$.
\end{example}\nopagebreak[4]
\noindent\textit{Verification:} see Supplemental Appendix~\ref{supp:illustrations}.

Within the cascade class, pressure changes whose assessment determines whether the project proceeds. Without it, only the sceptical member can lead, and her demanding approval rule admits 16 per cent of projects. The favourable member approves more often, but even her informed endorsement, which raises the probability of good quality to $4/5$, leaves the sceptical follower with a negative material payoff from joining. Public pressure makes that same endorsement acceptable. The favourable member remains willing to investigate because evidence lets her distinguish projects worth approving from those she would reject, whereas refusing leaves only uninformed approval or rejection. Pressure therefore raises the best cascade's implementation probability from $0.16$ to $0.40$.\footnote{The choice $\kappa_2=6$ makes the refusal continuation simple: member 2 rubber stamps, giving $D_1^P=0<I_1(1/2)=9/50$. At the neutral prior, the smallest feasible value is $\kappa_2=1/5$: it gives $\beta_2^1=1/10$, just satisfying the follower's approval constraint. After refusal, member 2 instead investigates with cutoff $3/5$, giving $D_1^P=3/20<9/50$. Below $1/5$, persuasion fails. This minimum is not a sufficient lower bound: for example, $\kappa_2=3/5$ gives $D_1^P=0.182>9/50$, so the leader refuses.}

This gain comes from making one investigator's endorsement sufficient for agreement. A second investigation, however, can itself encourage approval by screening out bad projects. The next subsection shows why a sponsor seeking implementation may therefore prefer to protect scrutiny from public pressure rather than build support sequentially.

\subsection{Preserving scrutiny through simultaneous decisions}\label{sec:example}

A reviewer may consent because she expects a colleague to examine the project before it proceeds. Her willingness to approve therefore depends not only on her own evidence, but also on the scrutiny that remains after her decision. The disagreement over eteplirsen discussed in the introduction motivates the question of whether that later review remains an effective safeguard once public support has built. In the model, pressure can make the follower approve without investigating, leaving the first reviewer to rely on her own evidence alone. Anticipating this loss of scrutiny, she requires stronger evidence to approve. Simultaneous decisions can preserve both assessments by preventing either endorsement from creating pressure before the other acts. At the neutral prior \(\mu_0=1/2\), both simultaneous public incentives are zero, making this comparison particularly transparent.

Consider pressure strong enough to make the second voter approve even at the worst material posterior. The following proposition shows that every feasible sequential procedure is then a cascade: the follower rubber stamps, and the investigator's best refusal payoff is zero. The best cascade therefore gives implementation probability
\[
Q_C=\max\bigl(\{Q_i:I_i(1/2)\ge0,\ i=1,2\}\cup\{0\}\bigr),
\]
where zero applies if neither member is willing to investigate. The sponsor's remaining choice is whether simultaneous scrutiny can do better.

\begin{proposition}[Strong pressure removes sequential scrutiny]\label{prop:public-screening}
Suppose $\mu_0=1/2$ and, for both members,
\[
w_i(1/2)<0,\qquad \kappa_i(2q-1)\ge L-a_i.
\]
Every sequential procedure with positive implementation is a cascade. A cascade through $i$ is feasible exactly when $I_i(1/2)\ge0$, giving probability $Q_i$. Simultaneous two-investigator procedures retain their benchmark cutoffs and feasibility conditions. The sponsor therefore chooses between the best cascade, with value $Q_C$, and the best feasible simultaneous two-investigator procedure.
\end{proposition}\nopagebreak[4]
\noindent\textit{Proof:} see Appendix~\ref{app:screening}.

Under the stated pressure bound, the follower would approve even if she knew the project was bad. Evidence can no longer change her decision, so she will not pay to acquire it. Merely offering a second review therefore cannot provide the scrutiny on which the first member might rely. Because the first member dislikes uninformed implementation, she must investigate for the project to proceed. If she refuses, approving would simply secure the follower's rubber stamp, while rejecting gives zero. Investigation is therefore feasible exactly when $I_i(1/2)\ge0$. A simultaneous one-investigator route cannot beat the cascade through the same member, leaving simultaneous scrutiny as the only possible improvement.

The regulatory implication is that scheduling a later review does not ensure that further scrutiny occurs. The review adds information only while its reviewer remains willing to assess the evidence. Once visible support makes approval optimal at every signal, the same stage supplies another endorsement rather than another independent assessment. An organisation seeking that additional scrutiny must therefore elicit reviewers' assessments before earlier positions become visible. Keeping positions private until every reviewer has acted can serve the same purpose when the audience cannot infer earlier approvals from the review's continuation.

Preserving scrutiny need not increase implementation: the second investigator may reject projects that a cascade would pass. But her screening also makes weaker evidence acceptable to the other member, as \eqref{eq:implementation-decomposition} shows. With a common signal technology and identical material preferences, the next result gives explicit cost thresholds determining when simultaneous scrutiny maximises the sponsor's implementation probability, when one investigation does so, and when implementation is impossible.

For this comparison, write $\lambda=L/G$ and define
\begin{equation}\label{eq:public-cost-thresholds}
\tilde t=1-\frac{8}{3+\sqrt{1+8\lambda}},\qquad
c_S=\frac{G(3+\tilde t)(1+\tilde t)^2}{16},\qquad
c_C=\frac{G}{2(1+\lambda)},
\end{equation}
where $\tilde t$ is the common simultaneous cutoff, and $c_S$ and $c_C$ are the highest costs that sustain simultaneous scrutiny and a cascade, respectively.

\begin{corollary}[Optimal procedure as investigation costs vary]\label{cor:public-cost-regions}
Suppose $\mu_0=1/2$, $a_1=a_2=0$, both members have signal densities \eqref{eq:linear-signals}, $\lambda=L/G\in[3/2,2]$, and $\kappa_i(2q-1)\ge L$ for each member. Then $0<c_S<c_C$, and:
\begin{enumerate}
\item For $0<c\le c_S$, simultaneous investigation by both members gives the sponsor a strictly higher implementation probability than every sequential or one-investigator procedure.
\item For $c_S<c\le c_C$, a cascade in either order and simultaneous voting with one investigator are equally optimal for the sponsor, each giving implementation probability $1/(1+\lambda)$.
\item For $c>c_C$, no admissible procedure implements with positive probability.
\end{enumerate}
\end{corollary}\nopagebreak[4]
\noindent\textit{Proof:} see Appendix~\ref{app:screening}.

When evidence is cheap, simultaneous scrutiny makes consent easier to obtain: each reviewer accepts weaker evidence because the other also screens the project, and the extra approvals outweigh those blocked by the second vote. But while simultaneous decisions remove pressure from earlier endorsements, each investigation must still be worth its cost. Above $c_S$, each member would rather rely on the other's scrutiny than pay for her own evidence, so both investigations cannot be sustained. One member remains willing to investigate without the other's screening until $c_C$. Above that cost, neither member is willing to start the process by investigating or approving uninformed, so implementation is impossible. These cost regions identify the sponsor's optimal admissible procedure under the corollary's restrictions. Section~\ref{sec:public-routes} gives the general comparison beyond them.

The following example illustrates the low-cost region and shows how public pressure changes the procedure needed to sustain scrutiny.

\begin{example}[The loss of sequential scrutiny]\label{ex:screening}
Let $G=1$, $L=3/2$, $c=1/20$, $a_1=a_2=0$, and use \eqref{eq:linear-signals} at $\mu_0=1/2$. Without public-evaluation concerns, sequential and simultaneous investigation by both members both maximise the sponsor's implementation probability, giving $Q\approx 0.424$. With $q=3/4$ and $\kappa_1=\kappa_2=4$, only simultaneous scrutiny attains this value. Every sequential procedure gives at most $0.4$.
\end{example}\nopagebreak[4]
\noindent\textit{Verification:} see Supplemental Appendix~\ref{supp:illustrations}.

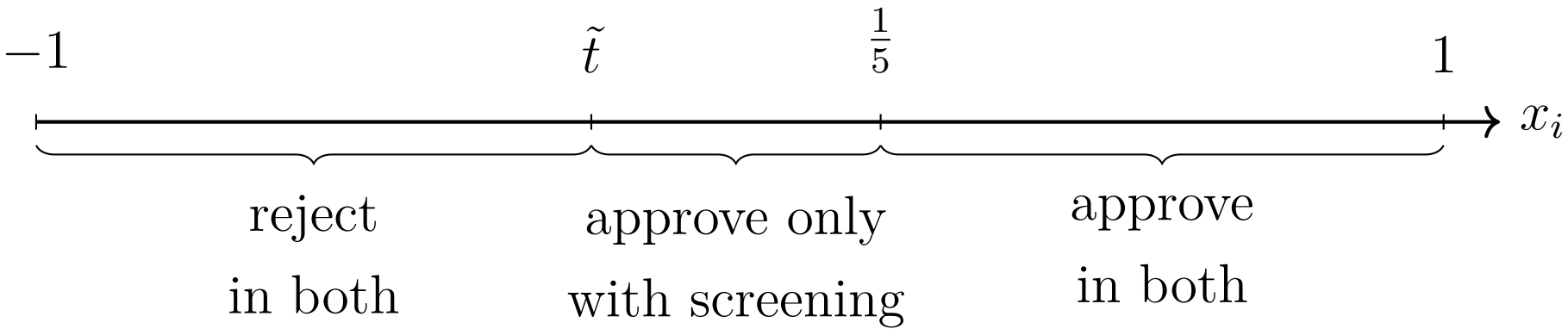
\begin{figure}[htbp]
\onehalfspacing
\centering
\caption{Loss of scrutiny raises the first voter's cutoff}\label{fig:screen}
\begin{tikzpicture}[x=5.4cm,y=1cm]
\draw[->,thick] (-1,0)--(1.08,0) node[right] {$x_i$};
\foreach \x/\lab in {-1/$-1$,-0.2111/$\tilde t$,0.2/$\tfrac15$,1/$1$}{\draw (\x,.06)--(\x,-.06);\node[above=5pt] at (\x,.06){\lab};}
\foreach \a/\b/\txt in {-1/-0.2111/{reject\\in both},-0.2111/0.2/{approve only\\with screening},0.2/1/{approve\\in both}}{\draw[decorate,decoration={brace,mirror,amplitude=4pt}] (\a,-.18)--(\b,-.18) node[midway,below=7pt,align=center]{\txt};}
\end{tikzpicture}
\par\medskip
\begin{minipage}{\linewidth}
\onehalfspacing
\footnotesize
\textit{Note:} In Example~\ref{ex:screening}, losing the second investigation raises the first member's cutoff from $\tilde t$ to $1/5$.
\end{minipage}
\end{figure}

With public pressure, the first reviewer becomes more demanding because she can no longer rely on her colleague's assessment. Without pressure, the colleague investigates and may reject, allowing the first reviewer to approve at cutoff $\tilde t \approx -0.211$. With pressure, that colleague would simply agree, so the first reviewer applies the sole-investigator cutoff $1/5$. Figure~\ref{fig:screen} shows the signals she accepts with screening but rejects without it. Her own public incentive is zero in both cases: the response comes entirely from anticipating what the other reviewer will do.

Simultaneous decisions restore the incentive to scrutinise by shielding each reviewer from the other's endorsement. Both can then rely on the other's screening, sustaining implementation probability $0.424$ rather than the sequential maximum of $0.4$. The sponsor thereby recovers the same maximum implementation probability as without pressure, but doing so now requires simultaneous scrutiny. Preserving a credible possibility of rejection therefore makes consent easier to obtain.

The neutral prior isolates pressure generated by earlier endorsements from pressure created by initial public optimism or pessimism. In the environments studied above, the strict comparisons persist for nearby priors while the relevant refusal continuations remain feasible. Supplemental Appendix~\ref{supp:nearby-priors} verifies this local robustness. At more extreme priors, initial beliefs may instead dominate the procedural effect. The general comparison that follows accommodates arbitrary initial public incentives, signal technologies and pressure weights.

\subsection{The complete procedure comparison}\label{sec:public-routes}\label{sec:sponsor-choice}

The preceding results identify when pressure helps a cascade and when it instead favours simultaneous scrutiny. To determine the sponsor's optimum more generally, we must compare every way of obtaining both approvals. Under pure strategies, each member decides whether to investigate before seeing her signal, without randomising. Because rejection ends a sequential procedure, any path to implementation then involves two rubber stamps, one investigation or two investigations. Table~\ref{tab:public-routes} organises these possibilities into six route tests, T0--T5, considering both assignments of members to $i,j$. Simultaneous rubber stamping need not be tested separately: moving one vote after the other weakly raises the follower's public incentive, since $\beta_j^1\ge\beta_j^0$, and therefore preserves both approvals and implementation with probability one.

Each investigation route must first make voting optimal after the investigator observes her signal. A sole investigator uses
\begin{equation}\label{eq:public-cutoffs-sole}
x_i\ge t_i\quad\Longleftrightarrow\quad w_i(\pi_i(x_i;\mu_0))+\beta_i^k\ge0,
\end{equation}
with $k=0$ if first or simultaneous and $k=1$ after an uninformed approval. Two sequential investigators under $i\to j$ satisfy
\begin{equation}\label{eq:public-cutoffs-sequential}
\begin{aligned}
x_i\ge t_i&\quad\Longleftrightarrow\quad V_i(\pi_i(x_i;\mu_0);t_j)+\beta_i^0\ge0,\\
x_j\ge t_j&\quad\Longleftrightarrow\quad w_j(\pi_j(x_j;\mu_i^+(t_i)))+\beta_j^1\ge0.
\end{aligned}
\end{equation}
Under simultaneous investigation, both instead satisfy
\begin{equation}\label{eq:public-cutoffs-simultaneous}
x_i\ge t_i\quad\Longleftrightarrow\quad V_i(\pi_i(x_i;\mu_0);t_j)+\beta_i^0\ge0,
\qquad i\ne j.
\end{equation}
With two investigators, each member's cutoff depends on the other's, so the voting conditions may admit several solutions. Each solution is a candidate for the route's incentive test, including unconditional voting rules. Its implementation probability is
\begin{equation}\label{eq:public-route-probabilities}
\begin{aligned}
Q_i^P&=\sum_\theta\Pr(\theta)\rho_i^\theta(t_i) &&\text{with one investigator},\\
Q_{ij}^P&=\sum_\theta\Pr(\theta)\rho_i^\theta(t_i)\rho_j^\theta(t_j) &&\text{with two investigators}.
\end{aligned}
\end{equation}
These probabilities use the cutoffs of the particular route and solution being tested. If a procedure supports multiple equilibria, selection favours the one with the highest implementation probability.

We must also check that, when asked by the sponsor, each investigator is willing to acquire evidence before observing her signal, and that any uninformed member is willing to approve. For these comparisons, define
\begin{align}
\mathcal I_i^{P,k}(\mu;s)&=\mathbb E_\mu[(V_i(\pi_i(x_i;\mu);s)+\beta_i^k)_+]-c,\label{eq:public-route-value}\\
R_i^{P,k}(\mu;s)&=(V_i(\mu;s)+\beta_i^k)_+,\label{eq:refusal-payoff}
\end{align}
to be member $i$'s investigation payoff and refusal payoff, respectively, when the other member follows cutoff $s$. Both expressions also apply to the benchmark by setting $\kappa_i=0$, so $\beta_i^k=0$. A first sequential investigator compares investigation with $D_i^P$, which incorporates the sponsor's choice among feasible refusal continuations. A simultaneous or final investigator instead compares with $R_i^{P,k}$, since refusal leaves the other member's prescribed vote unchanged. The following lemma states the selection rule for the complete two-member comparison. Table~\ref{tab:public-routes} then supplies the route-by-route feasibility tests: optimal voting after a signal, willingness to investigate and willingness to approve without evidence.

\begin{lemma}[Complete two-member procedure comparison]\label{prop:optimal-public}
Under the fixed-$q$ audience rule, a positive-implementation route is feasible if and only if it satisfies its voting, investigation and uninformed-approval conditions in Table~\ref{tab:public-routes}. Within the admissible procedure class:
\begin{itemize}
\item If a no-investigation route is feasible, it implements with probability one and is optimal for the sponsor.
\item Otherwise, the sponsor chooses the feasible one- or two-investigator route with the highest probability in \eqref{eq:public-route-probabilities}. If none is feasible, implementation is impossible.
\end{itemize}
The comparison includes both assignments of members and every solution of the relevant voting condition.
\end{lemma}\nopagebreak[4]
\noindent\textit{Proof:} see Appendices~\ref{app:feasibility}--\ref{app:attainment}.

The lemma reduces procedure choice to a finite checklist. Along any path that implements, each member either approves without evidence or investigates and follows one of the cutoff solutions above. A rejection ends the route. The resulting possibilities are exactly T0--T5. Each row of Table~\ref{tab:public-routes} first checks that the prescribed votes are optimal, then that members are willing to investigate or approve without evidence, including after a refusal. The sponsor can therefore discard the routes that fail an incentive condition and compare the implementation probabilities of those that remain.

\begin{table}[!htb]
\onehalfspacing
\centering
\caption{Route tests and implementation probabilities}\label{tab:public-routes}
\renewcommand{\arraystretch}{1}
\begin{tabular}{@{}>{\raggedright\arraybackslash}p{0.32\linewidth}p{\dimexpr0.60\linewidth-4\tabcolsep\relax}>{\raggedleft\arraybackslash}p{0.08\linewidth}@{}}
\toprule
Route & Incentive constraints & $Q$\\
\midrule
\textbf{T0:} Two rubber stamps, $i\to j$ &
$\begin{aligned}[t]i:\quad&w_i(\mu_0)+\beta_i^0\ge0,\\j:\quad&w_j(\mu_0)+\beta_j^1\ge0\end{aligned}$ & $1$\\
\addlinespace[7pt]
\textbf{T1:} Cascade $i\to j$ &
$\begin{aligned}[t]i:\quad&\text{Voting: }\eqref{eq:public-cutoffs-sole},\ k=0;\\&\mathcal I_i^{P,0}(\mu_0;-\infty)\ge D_i^P,\\j:\quad&w_j(\mu_i^+(t_i))+\beta_j^1\ge0\end{aligned}$ & $Q_i^P$\\
\addlinespace[7pt]
\textbf{T2:} $j$ approves first &
$\begin{aligned}[t]i:\quad&\text{Voting: }\eqref{eq:public-cutoffs-sole},\ k=1;\\&\mathcal I_i^{P,1}(\mu_0;-\infty)\ge R_i^{P,1}(\mu_0;-\infty),\\j:\quad&V_j(\mu_0;t_i)+\beta_j^0\ge0\end{aligned}$ & $Q_i^P$\\
\addlinespace[7pt]
\textbf{T3:} Only $i$, simultaneous &
$\begin{aligned}[t]i:\quad&\text{Voting: }\eqref{eq:public-cutoffs-sole},\ k=0;\\&\mathcal I_i^{P,0}(\mu_0;-\infty)\ge R_i^{P,0}(\mu_0;-\infty),\\j:\quad&V_j(\mu_0;t_i)+\beta_j^0\ge0\end{aligned}$ & $Q_i^P$\\
\addlinespace[7pt]
\textbf{T4:} Two investigators, $i\to j$ &
$\begin{aligned}[t]i:\quad&\text{Voting: }\eqref{eq:public-cutoffs-sequential};\\&\mathcal I_i^{P,0}(\mu_0;t_j)\ge D_i^P,\\j:\quad&\text{Voting: }\eqref{eq:public-cutoffs-sequential};\\&\mathcal I_j^{P,1}(\mu_i^+(t_i);-\infty)\ge R_j^{P,1}(\mu_i^+(t_i);-\infty)\end{aligned}$ & $Q_{ij}^P$\\
\addlinespace[7pt]
\textbf{T5:} Two investigators, simultaneous &
$\begin{aligned}[t]i:\quad&\text{Voting: }\eqref{eq:public-cutoffs-simultaneous};\\&\mathcal I_i^{P,0}(\mu_0;t_j)\ge R_i^{P,0}(\mu_0;t_j),\\j:\quad&\text{Voting: }\eqref{eq:public-cutoffs-simultaneous}\text{ with }i,j\text{ exchanged};\\&\mathcal I_j^{P,0}(\mu_0;t_i)\ge R_j^{P,0}(\mu_0;t_i)\end{aligned}$ & $Q_{ij}^P$\\
\bottomrule
\end{tabular}
\par\medskip
\begin{minipage}{\linewidth}
\onehalfspacing
\footnotesize
\textit{Note:} $Q$ is the ex ante implementation probability, evaluated at each candidate's own cutoffs. Each test requires the informed-voting condition, where applicable, and the displayed investigation and uninformed-approval inequalities. Evidence is withheld from prescribed rubber stampers. Apply each test with $(i,j)=(1,2)$ and $(2,1)$. $D_i^P$ incorporates the feasible continuation after an observed refusal. $R_i^{P,k}$ is defined in \eqref{eq:refusal-payoff}.
\end{minipage}
\end{table}

The complete comparison places both effects within the same optimisation problem. Pressure can expand the set of feasible cascades by making an informed endorsement persuasive, yet it can also eliminate sequential scrutiny and make simultaneous investigation optimal for the sponsor. Her preferred procedure therefore depends on how visibility changes both consent and the incentives to acquire evidence.

With one investigator, order also determines who faces pressure from an earlier endorsement. In a cascade, it is the uninformed follower. Collecting the uninformed approval first instead puts pressure on the investigator. Under fixed $q$, this can lower her required posterior for approval and increase implementation relative to the cascade through her (Supplemental Appendix~\ref{supp:ordering}). Nonetheless, she must still prefer investigation to immediate approval. If both members willingly approve without evidence, the sponsor instead achieves implementation with certainty. A Bayesian audience recognises the uninformed approval as uninformative, so putting it first no longer raises the investigator’s public incentive to approve (Section~\ref{sec:bayesian-audience}).

\subsection{Material outcomes and committee surplus}\label{sec:material-outcomes}

Securing unanimous consent and selecting worthwhile projects are distinct objectives. Define the state-dependent implementation probability \(Q_\theta:=\Pr(\text{implementation}\mid\theta)\) and the expected total investigation cost \(C:=c\,\mathbb E[\text{number of investigations}]\). The sponsor values $Q=\mu_0Q_H+(1-\mu_0)Q_L$, while total committee material surplus is
\begin{equation}\label{eq:committee-material-surplus}
W=\mu_0Q_H(2G+a_1+a_2)-(1-\mu_0)Q_L(2L-a_1-a_2)-C.
\end{equation}
The measure $W$ captures committee material surplus. A measure of total social welfare would additionally incorporate public payoffs, the sponsor's benefit and any effects on outsiders.

For one investigator, $Q_\theta=\rho_i^\theta(t_i)$ and $C=c$. For two, $Q_\theta=\rho_i^\theta(t_i)\rho_j^\theta(t_j)$ and expected investigation cost is $2c$ under simultaneous scrutiny and $c[1+\Pr(i\text{ approves})]$ under sequential scrutiny. Thus whenever both timings sustain the same cutoffs, they have identical implementation outcomes and
\begin{equation}\label{eq:cost-saving}
W_{\rm seq}-W_{\rm sim}=c\Pr(i\text{ rejects}).
\end{equation}
The sponsor is indifferent between the two procedures, but the committee benefits from delaying the second cost. Table~\ref{tab:material-outcomes} shows how this saving interacts with project selection in the two examples.

\begin{table}[!htbp]
\onehalfspacing
\centering
\caption{Implementation and committee material outcomes}\label{tab:material-outcomes}
\renewcommand{\arraystretch}{1}
\begin{tabular}{@{}>{\raggedright\arraybackslash}p{0.42\linewidth}rrrrr@{}}
\toprule
Procedure & $Q_H$ & $Q_L$ & $Q$ & $C$ & $W$\\
\midrule
\multicolumn{6}{@{}l}{Example~\ref{ex:better-cascade}: the cascade leader}\\
Sceptical first$^{\dagger}$ & .2944 & .0256 & .1600 & .0200 & .1400\\
Favourable first$^{\ddagger}$ & .6400 & .1600 & .4000 & .0200 & .1400\\
\midrule
\multicolumn{6}{@{}l}{Example~\ref{ex:screening}: preserving scrutiny}\\
One investigation, simultaneous & .6400 & .1600 & .4000 & .0500 & .3500\\
Two simultaneous & .7130 & .1345 & .4237 & .1000 & .4113\\
Two sequential$^{\dagger}$ & .7130 & .1345 & .4237 & .0803 & .4311\\
\bottomrule
\end{tabular}
\par\medskip
\begin{minipage}{\linewidth}
\onehalfspacing
\footnotesize
\textit{Note:} $\dagger$ reports outcomes without public pressure, while $\ddagger$ reports outcomes with pressure. Unmarked rows are feasible with the same outcomes in both regimes. In Example~\ref{ex:better-cascade}, pressure enables the favourable-first cascade, which replaces sceptical first as the best cascade. In Example~\ref{ex:screening}, two sequential investigations are infeasible with pressure. A cascade is then feasible and gives the same outcomes as the one-investigator row. Values are rounded to four decimals.
\end{minipage}
\end{table}

The first comparison in Table~\ref{tab:material-outcomes} shows how a better cascade secures more consent: the more permissive reviewer leads the investigation. Her lower cutoff admits more projects in both states. In this example, the additional material gains from high-quality projects and losses from low-quality projects exactly offset for the committee as a whole. They are also unevenly distributed: member 1's net material payoff rises from $0.128$ to $0.180$, while member 2's falls from $0.012$ to $-0.040$ (Supplemental Appendix~\ref{supp:illustrations}). Public pressure makes the sceptical member willing to follow, even though she is materially worse off. Higher implementation therefore need not improve project selection or make both reviewers materially better off.

The second comparison separates the value of scrutiny from the material effect of pressure. Relative to a cascade, simultaneous investigation implements more projects in state $H$ and fewer in state $L$. These selection gains outweigh the second investigation cost, raising $W$ from $0.3500$ to $0.4113$. Without pressure, sequential scrutiny sustains the same state-contingent implementation probabilities while saving the second investigation whenever the first reviewer rejects, giving $W=0.4311$. Sequential and simultaneous scrutiny tie for the sponsor without pressure, whereas pressure removes the higher-surplus sequential option. It therefore lowers the maximum committee surplus attainable among sponsor-optimal procedures from $0.4311$ to $0.4113$. Realised surplus also falls if the sponsor would otherwise select sequential scrutiny.

\subsection{Robustness to a Bayesian audience}\label{sec:bayesian-audience}

A Bayesian audience preserves the paper's two headline mechanisms while changing the strength of pressure across histories. The voting and investigation conditions continue to depend on the audience's belief through $\beta_i(h)=\kappa_i[2\nu(h)-1]$. Bayesian inference determines that belief from the public procedure and equilibrium strategy, and thereby changes which procedures are feasible and preferred by the sponsor.

I keep evaluation payoffs, timing and information unchanged, and retain $\mu_0=1/2$ to compare directly with the two main results. The audience now uses the public procedure and primitives to anticipate members' strategies in the selected equilibrium. It therefore knows who investigates on path, although it observes neither investigation itself nor any private signal. A hidden refusal followed by approval remains indistinguishable from the prescribed informed approval.

A prescribed uninformed approval leaves public belief at $1/2$. Let $h_i^+$ denote the public history in which investigator $i$ has approved. A Bayesian audience then assigns
\[
\nu^R(h_i^+)=\frac{\tfrac12\rho_i^H(t_i)}{\tfrac12\rho_i^H(t_i)+\tfrac12\rho_i^L(t_i)}
=\mu_i^+(t_i),\qquad \beta_j^R(h_i^+)=\kappa_j[2\nu^R(h_i^+)-1],
\]
where the superscript \(R\) denotes \textit{rational} Bayesian audience updating. Under strict MLR, an informative cutoff approval is still good news: it raises the audience’s belief above the prior and creates pressure to agree, although the posterior may exceed or fall below \(q\). After a hidden refusal and approval, the audience retains this on-path inference while the follower, who observes the refusal, retains material belief $1/2$. Let $D_i^R$ be the leader's refusal payoff under the sponsor's preferred continuation feasible at those beliefs, constructed in Appendix~\ref{app:bayesian-audience}. The following proposition shows which ordering advantage disappears under Bayesian updating and gives conditions under which the two main effects survive.

\begin{proposition}[Public pressure with a Bayesian audience]\label{prop:bayesian-audience}
At $\mu_0=1/2$:
\begin{enumerate}
\item \textbf{The uninformed-first pressure advantage disappears:} Simultaneous procedures retain their benchmark incentives. With one investigator, collecting the uninformed approval first is equivalent to simultaneous voting in feasibility and implementation probability.
\item \textbf{The better-cascade effect survives:} Under the benchmark assumptions of Proposition~\ref{prop:new-cascade}, the best cascade improves if and only if
\[
\kappa_2(2\mu_1^+-1)\ge-w_2(\mu_1^+),\qquad I_1(1/2)\ge D_1^R.
\]
The favourable-first cascade then gives $Q_1>Q_2$.
\item \textbf{The simultaneous-scrutiny result survives:} Under the material restrictions of Corollary~\ref{cor:public-cost-regions} and $\kappa_i\ge G+3L$, the same cost thresholds select simultaneous scrutiny, one investigation and no implementation. In the intermediate region, collecting the uninformed approval first also ties the optimal one-investigator routes.
\end{enumerate}
\end{proposition}\nopagebreak[4]
\noindent\textit{Proof:} see Appendix~\ref{app:bayesian-audience}.

The proposition shows that the two headline mechanisms do not require mistaken inference. An informed endorsement gives a Bayesian audience reason to view the project more favourably, which makes agreement more attractive to the next reviewer. That pressure can secure her consent or induce her to dispense with investigation. When the earlier reviewer relies on the assessment expected to follow, the anticipated loss of scrutiny can in turn make her less willing to approve. Bayesian updating therefore preserves the core link between visible support and procedure choice.

The fixed-$q$ rule generates additional rankings by assigning pressure to endorsements that a Bayesian audience recognises as uninformative. In particular, the advantage from collecting an uninformed approval first disappears under rational inference, while the better-cascade and simultaneous-scrutiny effects remain under the proposition's conditions. Larger committees add a further dependence margin because support can accumulate across several followers. I next characterise how this changes cascade order and the number of investigations the sponsor protects before any endorsement becomes visible.

\section{Procedure design in larger committees}\label{sec:third-voter}

The two-member analysis isolates how public pressure can sustain a better cascade while displacing the scrutiny on which an earlier approval relies. Arbitrary finite committees turn these mechanisms into a richer procedure-design problem. The sponsor can choose the order in which an informed endorsement reaches the remaining members, and she can protect several investigations from earlier support by placing them in the same round. I first characterise which larger cascades are feasible. I then show that, under the baseline fixed-accuracy rule, sufficiently strong pressure imposes a block structure on the entire procedure: scrutiny occurs before public endorsements, after which consensus is built without further investigation.

For this section, consider a committee $\mathcal N=\{1,\ldots,n\}$, $n\ge2$, operating under unanimity. The sponsor may approach members in successive rounds. Members approached in the same round act simultaneously, and their completed votes become public before the next round. Evidence access and equilibrium are otherwise as in Section~\ref{sec:model}, including the recursive no-abandonment requirement after refusals. The two-member procedures studied above are the special case $n=2$.

\subsection{Ordering a larger cascade}\label{sec:larger-cascades}

Proposition~\ref{prop:new-cascade} showed that introducing public pressure can make a favourable investigator persuasive in a two-member cascade. With more followers, the sponsor must also decide how to build enough support to secure every remaining approval. Begin with a one-investigator cascade at $\mu_0=1/2$. Member $i$ investigates first. After her approval, the remaining members receive no evidence and are approached sequentially. Every follower shares the posterior $\mu_i^+$. This belief exceeds the prior when the leader's voting rule is informative and equals the prior when she approves at every signal. The followers' prescribed approvals add no material information, although the fixed-$q$ rule makes the public incentive grow with each endorsement.

For follower $j\ne i$, define the first position at which she is willing to join the cascade,
\begin{equation}\label{eq:persuasion-requirement}
d_{ij}:=\min\bigl\{k\in\{1,\ldots,n-1\}:w_j(\mu_i^+)+\beta_j^k\ge0\bigr\},
\end{equation}
with $d_{ij}=\infty$ if the set is empty. Here $k$ is the number of approvals already observed: the first follower acts at $k=1$, and the last at $k=n-1$. Thus $d_{ij}$ measures how much visible support follower $j$ requires before approving.

The leader must also be willing to acquire the evidence behind the cascade. Let $\Gamma_{-i}$ collect the admissible continuations after $i$ refuses to investigate and approves. When some feasible continuation implements with positive probability, no-abandonment restricts $\Gamma_{-i}$ to such continuations; otherwise it contains stopping. For $\gamma\in\Gamma_{-i}$, let $p_\theta(\gamma)$ be its implementation probability in state $\theta$ and define the leader's refusal payoff
\begin{equation}\label{eq:larger-refusal-payoff}
R_i^P(\gamma):=
\max\left\{0,\frac12p_H(\gamma)(G+a_i)-\frac12p_L(\gamma)(L-a_i)\right\}.
\end{equation}

Order the followers' requirements as $d_{i(1)}\le\cdots\le d_{i(n-1)}$. The following proposition separates the ordering problem from the leader's acquisition incentive.

\begin{proposition}[Building a larger cascade]\label{prop:larger-cascade}
Fix a prospective leader $i$ with $Q_i>0$. A one-investigator cascade led by $i$ is feasible if and only if
\begin{equation}\label{eq:larger-cascade-conditions}
d_{i(r)}\le r\quad\text{for every }r=1,\ldots,n-1,
\qquad I_i(1/2)\ge R_i^P(\gamma)
\quad\text{for some }\gamma\in\Gamma_{-i}.
\end{equation}
When feasible, approaching followers in weakly increasing order of $d_{ij}$ sustains the cascade, which implements with probability $Q_i$. The best cascade uses the feasible leader with the highest $Q_i$.
\end{proposition}\nopagebreak[4]
\noindent\textit{Proof:} see Appendix~\ref{app:larger-committees}.

The ordering condition has a simple interpretation. Members willing to follow the original endorsement must approve first, allowing their visible support to bring on board members with greater material reservations or weaker public concerns. A reluctant follower therefore need not be persuaded by the investigator alone if easier followers can generate the additional support she requires. The leader's investigation condition is different because she compares acquiring evidence with the payoff from a credible continuation after refusal. Stronger pressure can make followers easier to recruit on path while also sustaining a more attractive continuation after refusal. Its effect on the leader's incentive to investigate is therefore ambiguous.

This ordering advantage arises when the audience treats each prescribed approval as fresh evidence. Doing so combines incentive neglect---failing to account for the access and incentives producing a rubber stamp---with correlation neglect, which treats approvals driven by the same original evidence as independent confirmation \citep{eyster2010naive,enke2019correlation,grebe2008cascade}. Denote this \textit{neglecting} audience by $N$ and the \textit{aware} audience by $A$. Both assign the leader's endorsement perceived accuracy $q$, but $A$ recognises that prescribed rubber stamps add no information. Under $A$, every follower continues to face $\beta_j^1$, so the cascade requires $w_j(\mu_i^+)+\beta_j^1\ge0$ for all $j\ne i$. Under $N$, early followers can instead generate the pressure needed to bring later members on board. The next example shows that this difference can change the best cascade leader, not merely the order of otherwise identical followers.

\begin{example}[Inference neglect improves the best cascade]\label{ex:three-member}
Use \eqref{eq:linear-signals}, $G=1$, $L=3/2$, $\mu_0=1/2$, $c=1/200$, and
\[
(a_1,a_2,a_3)=(0,0,-4/5),\qquad q=3/4,\qquad
(\kappa_1,\kappa_2,\kappa_3)=(1,1,1/2).
\]
Under $A$, only the sceptical member 3 can lead a cascade, giving implementation probability $0.08$. Under $N$, either favourable member can lead with member 3 last, giving implementation probability $0.40$. These are the best cascades among all six orders.
\end{example}\nopagebreak[4]
\noindent\textit{Verification:} see Supplemental Appendix~\ref{supp:illustrations}.

When member 3 follows the favourable investigator immediately, one informed endorsement is insufficient to secure her approval. Under \(N\), the investigator can nevertheless lead a successful cascade if the other favourable member approves second and member 3 votes last. That intervening rubber stamp adds no material information, but it raises member 3's public incentive enough to secure her approval. Under $A$, the same ordering cannot help, so member 3 must investigate first and her demanding cutoff determines implementation. The example illustrates the general extension of Proposition~\ref{prop:new-cascade}: accumulated support can make a more permissive investigator persuasive, provided she remains willing to produce the evidence that starts the cascade.

\subsection{Separating scrutiny from consensus formation}\label{sec:protected-scrutiny}

Proposition~\ref{prop:public-screening} showed that pressure can remove the second investigation in a two-member sequence. The same force has a sharper implication in a larger committee under the neglecting audience $N$. Once an endorsement creates enough pressure to make approval optimal regardless of the evidence, a reviewer acting later will approve without paying to investigate. Her scrutiny can survive only if it is elicited before that support becomes public.

\begin{proposition}[Pressure front-loads scrutiny]\label{prop:frontload-scrutiny}
Under audience $N$, suppose $\mu_0=1/2$ and $\kappa_i(2q-1)\ge L-a_i$ for every member. In any positive-implementation equilibrium, every investigation occurs in the first round.
\end{proposition}\nopagebreak[4]
\noindent\textit{Proof:} see Appendix~\ref{app:larger-committees}.

\begin{figure}[htbp]
\onehalfspacing
\centering
\caption{Sequential review and protected scrutiny in a larger committee}\label{fig:protected-block}
\vspace{2ex}
\resizebox{\linewidth}{!}{\begin{tikzpicture}[
  x=1cm,y=1cm,
  >=Latex,
  reviewer/.style={draw,rounded corners=2pt,minimum width=2.15cm,minimum height=0.88cm,align=center,inner sep=4pt},
  endorsement/.style={draw,circle,minimum size=0.72cm,inner sep=0pt,font=\bfseries},
  stage/.style={draw=black!45,dashed,rounded corners=3pt,inner sep=8pt},
  flow/.style={->,thick},
  note/.style={font=\small,align=center},
  arrowlabel/.style={font=\scriptsize,align=center,fill=white,inner sep=1.5pt},
  panel/.style={font=\bfseries}
]

\node[panel,anchor=west] at (0,3.65) {(a) Fully sequential review};
\node[reviewer] (a1) at (1.35,2.25) {Reviewer 1\\investigates\\and approves};
\node[endorsement] (aplus) at (4.25,2.25) {$+$};
\node[reviewer] (a2) at (7.15,2.25) {Reviewer 2\\approves};
\node[note] (adots) at (9.55,2.25) {$\cdots$};
\node[reviewer] (an) at (12.0,2.25) {Reviewer $n$\\approves};

\node[arrowlabel,anchor=south] at (4.25,2.70) {endorsement visible};
\draw[flow] (a1) -- (aplus);
\draw[flow] (aplus) -- (a2);
\draw[flow] (a2) -- (adots);
\draw[flow] (adots) -- (an);

\node[note,anchor=north] at (9.55,1.43) {Later reviewers do not investigate};
\draw[decorate,decoration={brace,mirror,amplitude=4pt},thick]
  (5.95,1.57) -- (13.10,1.57);

\draw[black!35] (-0.2,0.65) -- (14.55,0.65);

\node[panel,anchor=west] at (0,0.05) {(b) Protected scrutiny};
\node[reviewer] (b1) at (1.15,-1.35) {Reviewer 1\\investigates};
\node[note] (bdots) at (3.35,-1.35) {$\cdots$};
\node[reviewer] (bm) at (5.55,-1.35) {Reviewer $m$\\investigates};
\node[stage,fit=(b1)(bdots)(bm)] (block) {};
\node[note,anchor=north] at (block.south) {$m$ simultaneous independent assessments};

\node[endorsement] (bplus) at (9.25,-1.35) {$+$};
\node[reviewer,minimum width=3.45cm] (bfollow) at (12.75,-1.35) {Reviewers $m+1,\ldots,n$\\approve};

\node[arrowlabel,anchor=south] at (8.85,-0.90) {endorsements visible};
\draw[flow] (block.east) -- (bplus);
\draw[flow] (bplus) -- (bfollow);

\node[note,anchor=north] at (7.1,-2.93)
  {All scrutiny occurs before any endorsement can influence another investigator.};
\draw[black!35] (-0.2,-3.73) -- (14.55,-3.73);
\end{tikzpicture}}
\par\medskip
\begin{minipage}{\linewidth}
\onehalfspacing
\footnotesize
\textit{Note:} Under the pressure condition in Proposition~\ref{prop:frontload-scrutiny}, a fully sequential procedure can sustain only the first reviewer's investigation. A protected block instead elicits $m$ simultaneous assessments before any endorsement becomes visible. Conditional on their approval, the remaining members approve without evidence.
\end{minipage}
\end{figure}
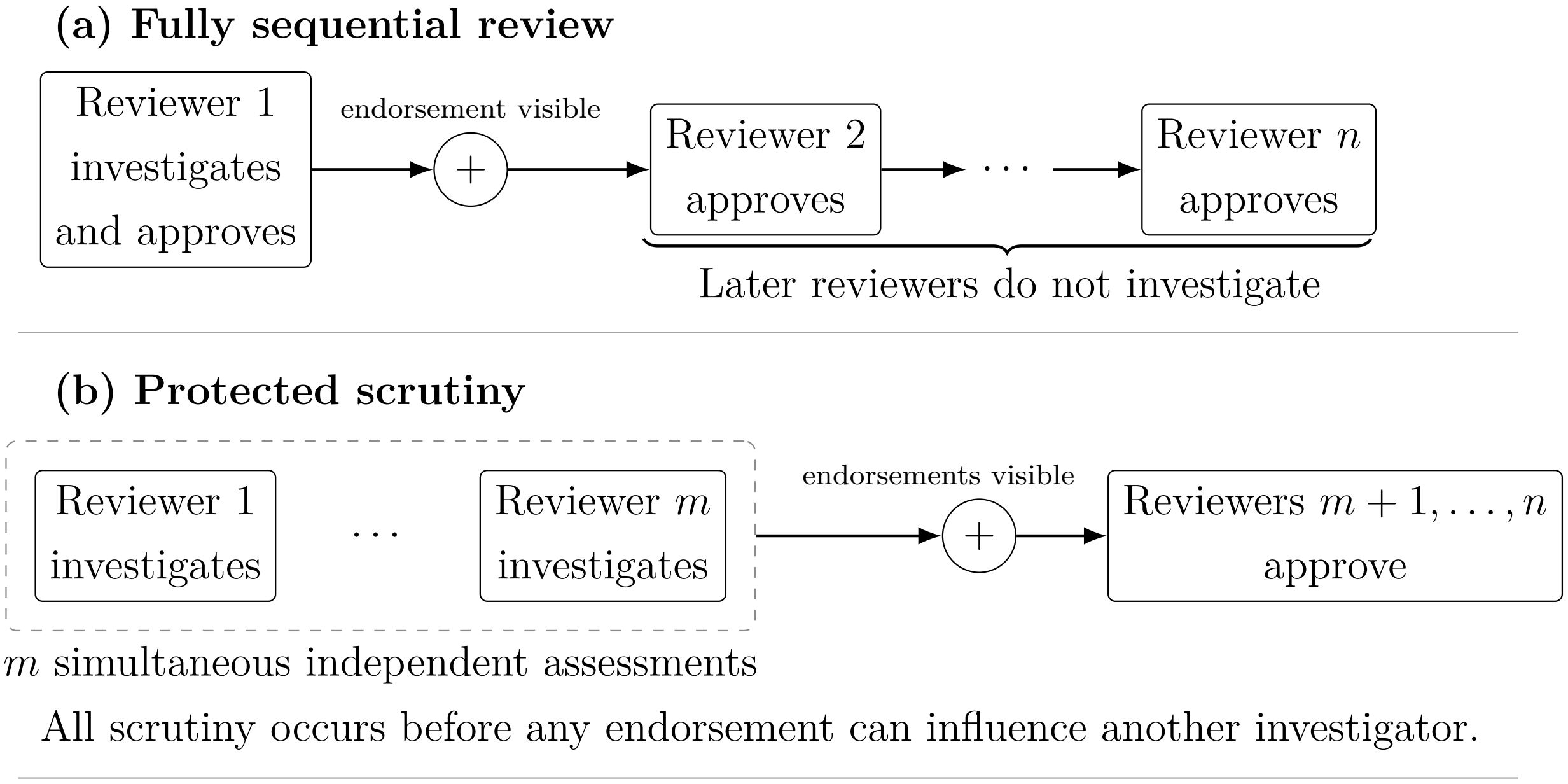

Proposition~\ref{prop:frontload-scrutiny} creates an endogenous separation between information production and consensus formation. Once every remaining reviewer would approve regardless of her evidence, no later investigation can affect either her vote or the approvals still required. She therefore saves the cost and approves without investigating. Adding reviewers later in a staged project or regulatory process cannot preserve scrutiny once visible support has made acquiescence inevitable. The procedure must instead elicit those assessments before the first endorsement becomes public, leaving the sponsor to choose the size and composition of an initial simultaneous block, as Figure~\ref{fig:protected-block} illustrates.

Under the aware audience $A$, no member investigates after an informed approval. The pressure bound makes every subsequent reviewer approve regardless of her evidence, so she saves the investigation cost. Audience $N$ yields the stronger first-round characterisation because every observed approval contributes to public pressure.

The resulting block structure reduces the sponsor's problem to choosing how much scrutiny to protect. This choice can be characterised explicitly under the same symmetry as Corollary~\ref{cor:public-cost-regions}: suppose members have $a_i=0$, common cost $c$, the signal densities in \eqref{eq:linear-signals}, and $\lambda:=L/G>1$. If $m$ members investigate in the first round, let $t^{(m)}$ be their common cutoff and define $h^{(m)}:=\rho^H(t^{(m)})$ and $\ell^{(m)}:=\rho^L(t^{(m)})$, their individual approval probabilities in states \(H\) and \(L\), respectively. The cutoff is the unique solution to
\begin{equation}\label{eq:m-investigator-cutoff}
\frac{1+t^{(m)}}{1-t^{(m)}}
\left(\frac{3+t^{(m)}}{1-t^{(m)}}\right)^{m-1}=\lambda.
\end{equation}
At this cutoff, an investigator is indifferent between approving and rejecting, accounting for the fact that implementation also requires the other $m-1$ investigators to approve.
The block's implementation probability and maximum sustainable investigation cost are
\begin{align}
Q^{(m)}&:=\frac{[h^{(m)}]^m+[\ell^{(m)}]^m}{2},\label{eq:m-investigator-probability}\\
c^{(m)}&:=\frac{G[h^{(m)}]^m-L[\ell^{(m)}]^m}{2}
-\left[\frac{G[h^{(m)}]^{m-1}-L[\ell^{(m)}]^{m-1}}{2}\right]_+,
\label{eq:m-investigator-cost}
\end{align}
where the threshold $c^{(m)}$ is the investigator's gross payoff from acquiring evidence minus her best payoff after refusing: approving while relying on the other assessments, or rejecting.

The following proposition reduces the sponsor's choice over all procedures to a choice of block size. Here, \textit{outcome-equivalent} means that the simpler procedure produces the same implementation probability in each state.

\begin{proposition}[The optimal protected block]\label{prop:optimal-protected-block}
For audience $N$, suppose $\mu_0=1/2$, $a_i=0$, members share the signal technology \eqref{eq:linear-signals} and cost $c>0$, $\lambda>1$, and $\kappa_i(2q-1)\ge L$ for every member. Then every positive-implementation procedure is outcome-equivalent to $m$ simultaneous first-round investigators followed by uninformed approvals, for some $m\in\{1,\ldots,n\}$. Such a block is feasible if and only if $c\le c^{(m)}$, and the sponsor's value is
\begin{equation}\label{eq:optimal-protected-block}
Q_n^*(c)=\max\bigl(\{Q^{(m)}:1\le m\le n,\ c\le c^{(m)}\}\cup\{0\}\bigr).
\end{equation}
Any maximising $m$ is an optimal amount of protected scrutiny for the sponsor.
\end{proposition}\nopagebreak[4]
\noindent\textit{Proof:} see Appendix~\ref{app:larger-committees}.

The reduction follows in two steps. Proposition~\ref{prop:frontload-scrutiny} places every investigation in the first round. Any uninformed approvals in that round can then be postponed until after the investigators act: they add no screening, and the pressure bound makes them willing to approve once an investigator has done so. The only substantive design choice is therefore the number $m$ of simultaneous investigators. Adding an investigator has two opposing effects: the larger block allows each member to accept weaker private evidence, but implementation requires another informed approval and each investigator must prefer paying the cost to relying on the rest of the block. Equations \eqref{eq:m-investigator-probability}--\eqref{eq:m-investigator-cost} capture this trade-off. The sponsor chooses the feasible block with the highest implementation probability, then uses the remaining members to complete the bandwagon. The protected-block characterisation thus collapses a multidimensional procedure-design problem into a single choice of how much scrutiny to insulate from visible support.

The two-member comparison already implies that protecting scrutiny can give the sponsor a strictly higher implementation probability than every fully sequential procedure for committees of any size.

\begin{corollary}[Protected scrutiny beats every sequential procedure]\label{cor:larger-protected-scrutiny}
Under the assumptions of Proposition~\ref{prop:optimal-protected-block}, suppose also that $\lambda\in[3/2,2]$ and $0<c\le c^{(2)}$. For every $n\ge2$, two simultaneous investigators followed by $n-2$ uninformed approvals implement with probability $Q^{(2)}>Q^{(1)}$. Every fully sequential procedure implements with probability at most $Q^{(1)}$. Hence no fully sequential procedure is optimal for the sponsor.
\end{corollary}\nopagebreak[4]
\noindent\textit{Proof:} see Appendix~\ref{app:larger-committees}.

The comparison with sequential review is immediate once scrutiny must occur in the first round. A fully sequential procedure has only one member in that round, so Proposition~\ref{prop:frontload-scrutiny} limits it to one investigation and implementation probability at most $Q^{(1)}$. A simultaneous pair instead protects both investigations from earlier endorsements. For the stated values of $\lambda$, their mutual screening yields $Q^{(2)}>Q^{(1)}$, and $c\le c^{(2)}$ ensures that both are willing to acquire evidence. The remaining members can then approve without evidence. Additional later reviewers can provide uninformed approvals, but they cannot restore the independent scrutiny displaced by visible support.

\section{Conclusion}\label{sec:conclusion}

Committee design shapes both how support builds and whether the evidence supporting it is produced. Settings ranging from pharmaceutical R\&D to regulatory review and central-bank deliberation make these margins especially salient: dissent can be costly and earlier positions can influence whether later assessments remain independent. These forces motivate the paper's central question of how organisations should assign scrutiny and sequence decisions when publicly observed support affects both agreement and incentives to investigate. The two-member analysis reveals the mechanisms, while the finite-committee analysis shows how they shape the architecture of the entire procedure.

Public pressure first changes how the sponsor can build consensus. It can make a favourable investigator's endorsement sufficient to persuade a sceptical colleague, improving the best cascade relative to the benchmark without public-evaluation concerns. With more followers, approaching members who require less visible support first sustains a cascade whenever some follower ordering is feasible. When prescribed approvals themselves generate public pressure, redundant support can bring more reluctant members on board and change the best cascade leader.

Public pressure also changes whether independent scrutiny can be sustained. An earlier reviewer may approve because a colleague will assess the proposal before it proceeds. If visible support makes that colleague acquiesce without investigating, the safeguard disappears and the initial reviewer becomes more demanding. The eteplirsen dispute \citep{fda2016eteplirsen} illustrates this concern about review expected to follow. Collecting assessments before colleagues' positions become visible preserves the later scrutiny on which early consent may depend.

The pressure-induced loss of later scrutiny yields a structural characterisation for committees of any finite size. When each endorsement generates sufficiently strong pressure, every investigation must precede the first public endorsement. In a tractable symmetric environment, every positive-implementation procedure is therefore outcome-equivalent to a simultaneous block of investigators followed by uninformed approvals. The sponsor's problem thus reduces to choosing how many assessments to protect before using their endorsements to secure the remaining votes. For a range of costs, this protected block gives her a strictly higher implementation probability than every fully sequential procedure. The result gives an organisational rationale for separating information production from consensus formation even when the sponsor's sole objective is implementation.

Both mechanisms also arise under Bayesian audience inference. An informative endorsement raises the audience's assessment of quality and makes subsequent agreement more attractive. Incentive and correlation neglect create an additional force by treating prescribed and dependent endorsements as fresh evidence. Bayesian inference therefore sustains the core link between visibility and procedure, while these forms of neglect create additional ordering advantages.

Obtaining unanimous consent, selecting worthwhile projects and economising on investigation are distinct objectives. Under the common signal technology and nested cutoffs in Proposition~\ref{prop:new-cascade}, the better cascade raises implementation in both states, including implementation of more low-quality projects. Simultaneous scrutiny can instead improve selection relative to a cascade, but requires investigations that a sequential procedure would sometimes avoid. These comparisons separate the sponsor's objective from committee material surplus: the sponsor values implementation, whereas surplus also reflects the state in which projects proceed and the cost of producing evidence.

The framework points to several natural extensions of the design problem. Institutions may commit to a procedure before committee composition is known, or choose committee size and membership alongside evidence access and voting order. Alternative aggregation rules and sponsor objectives would also extend the analysis beyond unanimity and implementation-seeking. Communication about private evidence and evaluation by future audiences would introduce further links between endorsement and scrutiny. The present focus on evaluation when votes are cast isolates the immediate pressure documented in public review.

\enlargethispage{\baselineskip}
Public pressure creates a central organisational trade-off: visible endorsements can help an advocate assemble support, yet the resulting pressure can displace the scrutiny on which earlier consent depends. Even a sponsor seeking implementation may therefore separate the production of evidence from the formation of visible consensus, shielding independent assessments before using their endorsements to build agreement. This design problem recurs in internal project review, regulatory review and other expert committees whenever early support can shape later scrutiny. How organisations allocate evidence and sequence visible decisions therefore determines not only whether consensus forms, but whether the scrutiny that gives it value is produced at all.

\clearpage
\appendix
\section{Incentives and the benchmark}\label{app:incentives}

\subsection{Voting and investigation incentives}\label{app:voting-incentives}

This subsection derives the voting and investigation conditions in Section~\ref{sec:incentives} and shows how a higher public incentive to approve changes investigation incentives, holding material beliefs and continuation strategies fixed.

\textbf{Voting rule:} let $A_H,A_L$ be the state-dependent probabilities of obtaining all other required approvals following $i$'s investigation and approval. Privacy and conditional independence make these probabilities independent of her signal. Her payoff from approving rather than rejecting at posterior $\pi$ is
\[
z_i(\pi)=\pi A_H(G+a_i)-(1-\pi)A_L(L-a_i)+\beta_i,
\]
which increases with $\pi$ whenever approval can implement, since $A_H(G+a_i)+A_L(L-a_i)>0$. At an interior belief, strict MLR makes the posterior increase with the signal. Higher signals therefore make approval more attractive: once approval is optimal, it remains optimal at every higher signal. This gives a cutoff rule, including always approving or always rejecting if the approval advantage never changes sign. If implementation is impossible in both states, the vote depends only on \(\beta_i\). If the state is already known, further evidence cannot change the preferred vote. Both cases therefore yield unconditional voting rules. At the cutoff itself, the member follows the payoff comparison, approving at indifference. The same reasoning applies to larger committees, with \(A_H,A_L\) representing the probabilities of obtaining all remaining approvals under their prescribed strategies.

\textbf{Investigation condition:} after observing her signal, the member chooses the better vote, earning $(z_i)_+=\max\{z_i,0\}$ relative to rejection. Her expected payoff from investigating is therefore $\mathbb E_\mu[(z_i)_+]-c$. If she refuses, she instead chooses between uninformed approval under the refusal continuation and rejection. Comparing these payoffs gives \eqref{eq:siic}.

\textbf{Effect of public pressure:} increase the public incentive by $\Delta\beta_i>0$, holding material beliefs and both continuations fixed. At each signal, the payoff from approval rises from $z_i$ to $z_i+\Delta\beta_i$, so
\[
0\le(z_i+\Delta\beta_i)_+-(z_i)_+\le\Delta\beta_i.
\]
Taking expectations, the investigation payoff rises by between zero and $\Delta\beta_i$. Uninformed approval receives the full increase $\Delta\beta_i$, while rejection remains normalised to zero. A higher public incentive to approve therefore makes investigation weakly more attractive relative to rejection, but weakly less attractive relative to uninformed approval. These comparisons do not include any change in the other members' continuation behaviour induced by pressure.

\subsection{Benchmark comparisons}\label{app:benchmark}

\begin{proof}[Proof of Lemma~\ref{prop:cascade-order}]
The common technology gives both members the same posterior function $\pi(x;\mu_0)$. Since $r_1\le r_2$, their approval regions are nested, giving $Q_1\ge Q_2$. Write $A_i=\{\pi(x_i;\mu_0)\ge r_i\}$. Iterated expectations gives
\[
\begin{aligned}
\mu_i^+&=\mathbb E[\mathbf1_H\mid A_i]
=\mathbb E[\mathbb E[\mathbf1_H\mid x_i,A_i]\mid A_i]
=\mathbb E[\pi(x_i;\mu_0)\mid \pi(x_i;\mu_0)\ge r_i],
\end{aligned}
\]
where the second equality conditions first on the signal, and the last uses the fact that the signal determines whether $A_i$ occurs. Raising $r_i$ removes only lower posteriors from this conditional mean, so $\mu_2^+\ge\mu_1^+$. Moreover, $\mu_2^+\ge r_2\ge r_1$, making member 1 willing to join. A feasible cascade implements exactly on its investigator's approval region, proving the ranking.
\end{proof}

\textbf{Timing and screening:} suppose $i$ investigates and approves before $j$ votes. Member $j$ combines this endorsement with her own signal $x_j$, giving posterior
\[
\frac{\mu_0\rho_i^H(t_i)f_j^H(x_j)}
{\mu_0\rho_i^H(t_i)f_j^H(x_j)+(1-\mu_0)\rho_i^L(t_i)f_j^L(x_j)}.
\]
Her expected payoff from implementation is nonnegative exactly when
\[
\mu_0\rho_i^H(t_i)f_j^H(x_j)(G+a_j)
\ge(1-\mu_0)\rho_i^L(t_i)f_j^L(x_j)(L-a_j).
\]
If $j$ instead votes first or simultaneously, she anticipates $i$'s screening. Expanding her approval condition $V_j(\pi_j(x_j;\mu_0);t_i)\ge0$ gives the same inequality. Thus the voting conditions coincide across timings, establishing \eqref{eq:joint-cutoffs}.

Another member’s scrutiny weakly lowers \(i\)’s approval cutoff relative to investigating alone. Under MLR, \(j\) approves at least as often in state \(H\) as in state \(L\), so \(\rho_j^H\ge\rho_j^L\). Both approval probabilities are positive whenever implementation is possible, by common support. Substituting their ratio \(\rho_j^L/\rho_j^H\le1\) into \eqref{eq:screening} shows that \(i\)’s required posterior is at most \(r_i\). Since her posterior increases with her signal, this gives \(\tilde t_i\le t_i\), up to probability-zero signals.

Finally, implementations occurring under both one and two investigations cancel from $Q_{ij}-Q_i$. The remaining events are those enabled by $i$'s lower cutoff and those blocked by $j$'s rejection, giving \eqref{eq:implementation-decomposition}.

\section{Feasibility and existence}

\subsection{The refusal continuation}\label{app:continuations}

After member $i$ refuses to investigate and approves, the remaining member $j$ retains material belief $\mu_0$ and faces public incentive $\beta_j^1$. The sponsor can seek her approval either without evidence or through investigation, provided she is willing to follow the prescribed continuation. Let $\mathcal C_j^P$ collect the feasible continuation plans. Plan $\mathrm{RS}$ withholds evidence and prescribes approval, while plan $\mathrm I$ offers evidence and uses the informed cutoff $s_j$ determined by $w_j(\pi_j(x_j;\mu_0))+\beta_j^1\ge0$. Write $s(\mathrm{RS})=-\infty$ and $s(\mathrm I)=s_j$ for their induced voting cutoffs. The two plans are available precisely when their respective incentive conditions hold:
\begin{equation}\label{eq:public-continuation-menu}
\begin{aligned}
\mathrm{RS}\in\mathcal C_j^P
&\quad\Longleftrightarrow\quad w_j(\mu_0)+\beta_j^1\ge0,\\
\mathrm I\in\mathcal C_j^P
&\quad\Longleftrightarrow\quad
\mathcal I_j^{P,1}(\mu_0;-\infty)\ge R_j^{P,1}(\mu_0;-\infty).
\end{aligned}
\end{equation}
The second inequality implies positive approval probability: an always-rejecting investigator could refuse and reject, saving $c$. If neither continuation qualifies, set $\mathcal C_j^P=\{\mathrm S\}$, where plan $\mathrm S$ stops and has $s(\mathrm S)=+\infty$. Otherwise no-abandonment excludes stopping. Define the lowest payoff from refusal that the sponsor can sustain through a feasible continuation,
\begin{equation}\label{eq:public-refusal-value}
D_i^P=\min_{\alpha\in\mathcal C_j^P}R_i^{P,0}(\mu_0;s(\alpha)).
\end{equation}
Member $i$ can still choose between uninformed approval and rejection, so the sponsor minimises this payoff only through the continuation offered to $j$. The finite menu ensures that the minimum is attained. Stopping does not remove the public payoff from approval: under plan $\mathrm S$ the payoff is $\max\{\beta_i^0,0\}$. Setting public incentives to zero defines $\mathcal C_j$ and $D_i$.

\subsection{Proof of Lemma~\ref{prop:optimal-public}}\label{app:feasibility}

\begin{proof}
When offered evidence, a member either investigates or does not: she has no private signal yet, and pure strategies exclude randomisation. Since rejection ends a sequential procedure, implementation must follow zero, one or two investigations. Table~\ref{tab:public-routes} covers each possibility under both timings, except simultaneous rubber stamping. That route requires $w_i(\mu_0)+\beta_i^0\ge0$ for both members. Whenever these conditions hold, sequential rubber stamping also implements with probability one, since $\beta_j^1\ge\beta_j^0$.

We can withhold evidence from a member who is prescribed to approve without investigating. This removes her option to investigate without changing her approval payoff or the information her vote conveys. If she would instead be offered evidence and refuse, withholding it supports the same uninformed continuation and votes. The audience does not observe refusal, so public evaluation is unchanged under fixed $q$.

\textit{Necessity:} after investigating, each member must follow her voting condition. Without investigating, she earns $w_i$ from approval if implementation is then certain, or $V_i$ if it depends on another member's signal, plus her public payoff. Comparing this with rejection gives the table's uninformed-approval inequalities. Investigation must also be preferable to refusal, as in \eqref{eq:siic}. For a simultaneous or final investigator, refusal leaves the other member's behaviour unchanged and gives $R_i^{P,k}$. For a first sequential investigator, the continuation must belong to \eqref{eq:public-continuation-menu}, so refusal gives at least $D_i^P$. These comparisons give the investigation inequalities.

\textit{Sufficiency:} take cutoffs satisfying a route's constraints and offer evidence only to its prescribed investigators. After a first refusal followed by approval, specify a continuation attaining \eqref{eq:public-refusal-value}. After a final refusal, prescribe the better uninformed vote. The continuation menu ensures that the remaining member is willing to follow this prescription. The table's inequalities then make investigation and uninformed approval optimal, while the voting conditions determine the best action at every signal. Members update by Bayes' rule after positive-probability informed approvals and retain their prior after uninformed actions. At an unreachable informed approval, specify a belief and an optimal continuation. Such choices do not affect the deviations tested here, since the first approval on any positive-implementation route occurs with positive probability. This constructs an equilibrium supporting the route and respecting no-abandonment.

Two uninformed approvals implement with probability one and are therefore optimal whenever feasible. Otherwise, the sponsor compares the remaining feasible routes and their cutoff solutions. The next proof establishes that a highest implementation probability is attained.
\end{proof}

\subsection{Existence of an optimal procedure under fixed public incentives}\label{app:attainment}

\begin{proof}
Under fixed $q$, and in the benchmark obtained by setting public incentives to zero, some feasible procedure attains the highest implementation probability. With two investigators, there may be infinitely many equilibrium cutoff pairs to compare. For each timing, I take feasible pairs approaching the supremum and show that their limit remains feasible. I then compare these maxima with the finitely many candidates involving at most one investigator.

Let $F_i$ be the prior signal distribution, which is atomless because both state distributions have densities. Write each cutoff as a quantile $u_i=F_i(t_i)\in[0,1]$, the fraction of signals below it. The endpoints represent always approving and always rejecting. Cutoffs within a gap in the signal support describe the same votes almost surely. Quantile pairs lie in the compact square $[0,1]^2$. Changing a quantile by $\varepsilon$ changes votes on a set $E$ with prior probability $\varepsilon$. Since $\varepsilon=\mu_0\Pr(E\mid H)+(1-\mu_0)\Pr(E\mid L)$,
\[
\Pr(E\mid H)\le \frac{\varepsilon}{\mu_0},
\qquad \Pr(E\mid L)\le \frac{\varepsilon}{1-\mu_0}.
\]
Thus a small change in quantiles changes votes only on a small-probability set in each state. Approval probabilities, implementation probabilities and bounded expected payoffs are consequently continuous in the quantiles.

Fix a two-investigator timing with positive supremum $M$, and choose feasible pairs $u^n$ with $Q(u^n)\to M$. Compactness gives a subsequence converging to $u^*$, and continuity gives $Q(u^*)=M$. We must still check incentives at this limit. In the sequential case, the first approval occurs with probability at least $Q(u^n)$, since implementation requires it. The denominator in Bayes' rule after that approval therefore stays bounded away from zero, so the second member's posterior converges. Its limit lies strictly between zero and one: by common support, a positive-probability approval event is possible in both states.

To check voting, let $z_i^n(x)$ be member $i$'s payoff from approval relative to rejection after signal $x$, given the continuation and public incentive at the $n$th feasible pair. Her cutoff is optimal almost surely if and only if
\begin{equation}\label{eq:optimal-voting-loss}
\mathbb E\left[(z_i^n(x))_+-\mathbf1_{\{x\ge t_i^n\}}z_i^n(x)\right]=0.
\end{equation}
The integrand is the nonnegative loss from following the cutoff rather than choosing the best vote. Both expected payoffs are continuous, so their equality is preserved at the limit. Strict MLR permits at most one indifferent signal when implementation is possible. At the cutoff itself, the member follows the payoff inequality, approving at indifference. This signal has probability zero and does not affect expected payoffs.

Investigation constraints are weak inequalities between continuous payoffs, so they also hold at the limit. An indifferent member follows the recommendation to investigate. After a first refusal and approval, the second member still has material belief $\mu_0$ and, under fixed $q$, public incentive $\beta_j^1$. Her willingness to investigate or rubber-stamp at this history does not depend on the on-path cutoffs. The feasible refusal continuations, $D_i^P$ and the no-abandonment restriction therefore remain unchanged. The equilibrium construction in Appendix~\ref{app:feasibility} then supports the limiting pair, which attains $M$.

With one investigator, the other member's on-path approval is certain, so informed voting requires $w_i(\pi_i(x;\mu_0))+\beta_i^k\ge0$. Strict MLR determines a unique approval region up to null events, including unconditional rules. Each choice of investigator and timing therefore gives at most one feasible implementation probability. Without investigation, implementation has probability zero or one. Comparing these finitely many values with the two-investigator maxima gives an optimal procedure whenever positive implementation is feasible. Otherwise, the sponsor's value is zero. Setting public incentives to zero gives the same conclusion for the benchmark.
\end{proof}

\section{The two public-pressure results}

\subsection{Proof of Proposition~\ref{prop:new-cascade}}\label{app:better-cascade}

\begin{proof}
At $\mu_0=1/2$, a cascade's first public incentive is zero, so its investigator uses the benchmark $t_i$ and earns $I_i(1/2)$. The common technology and $a_1>a_2$ give nested approval regions. Member 1 accepts member 2's endorsement by Lemma~\ref{prop:cascade-order}. The condition $I_2\ge D_2$ then makes that cascade feasible without pressure. The other cascade fails because $w_2(\mu_1^+)<0$.

The frequency ranking is strict. The follower's negative conditional payoff after member 1's approval implies that a positive-probability subset of member 1's approval region gives member 2 a negative informed implementation payoff. Member 2 rejects those signals, so $Q_1>Q_2$ even without continuity of the likelihood ratio.

With pressure, the favourable-first cascade requires exactly the follower's approval inequality and the first member's investigation inequality in Table~\ref{tab:public-routes}. These are \eqref{eq:better-cascade-conditions}. When they hold, the cascade gives $Q_1$. When they fail, no cascade can improve on $Q_2$, since the only other leader still gives $Q_2$ whenever feasible. This proves both directions.
\end{proof}

\subsection{Proof of Proposition~\ref{prop:public-screening} and Corollary~\ref{cor:public-cost-regions}}\label{app:screening}

\begin{proof}
Under the proposition's strong-pressure condition, the second member's approval payoff is nonnegative at every posterior. She therefore approves without paying $c$, both after informed approval and after observed refusal. A first uninformed member faces $w_i(1/2)<0$ and no public incentive, so sequential implementation requires her investigation. Refusal followed by approval would implement certainly and give that same negative payoff, whereas rejection gives zero. Thus the cascade's acquisition condition is $I_i(1/2)\ge0$. Simultaneous procedures retain benchmark incentives. A simultaneous sole investigator uses the same cutoff and must beat $\max\{w_i(1/2),0\}=0$, so any feasible such route is matched by a cascade through her. This proves the proposition.

For the corollary, write $\lambda=L/G$. With \eqref{eq:linear-signals},
\begin{equation}\label{eq:linear-tails}
\rho^H(t)=\frac{(1-t)(3+t)}4,\qquad
\rho^L(t)=\frac{(1-t)^2}4,\qquad
\mu^+(t)=\frac{3+t}{4}.
\end{equation}
A sole investigator uses $t=(\lambda-1)/(\lambda+1)$, giving $Q=1/(1+\lambda)$ and gross investigation payoff
\[
\frac{G}{2}\rho^H(t)-\frac{L}{2}\rho^L(t)
=\frac{G}{2(1+\lambda)}=c_C.
\]
This also equals the uninformed member's approval payoff under simultaneous voting. Hence the cascade and simultaneous one-investigator route are both feasible exactly when $c\le c_C$.

Under simultaneous scrutiny, each investigator must sometimes approve and sometimes reject. Otherwise, she could refuse to investigate and cast the same vote, saving \(c\) without changing the other member’s behaviour. Each cutoff is therefore interior, and member $i$ must be indifferent between approving and rejecting there, giving:
\[
Gf^H(t_i)\rho^H(t_j)=Lf^L(t_i)\rho^L(t_j).
\]
Substituting the signal densities in \eqref{eq:linear-signals} and approval probabilities in \eqref{eq:linear-tails} gives one equation for each member:
\[
\frac{1+t_i}{1-t_i}=\lambda\frac{1-t_j}{3+t_j},
\qquad
\frac{1+t_j}{1-t_j}=\lambda\frac{1-t_i}{3+t_i}.
\]
Dividing the first equation by the second and cancelling terms gives
\[
\frac{1+t_i}{3+t_i}=\frac{1+t_j}{3+t_j}.
\]
The left- and right-hand sides are strictly increasing in \(t_i\) and \(t_j\), respectively, so this equality requires \(t_i=t_j=\tilde t\). Substituting their common cutoff back into either voting condition yields
\[
\lambda=\frac{(1+\tilde t)(3+\tilde t)}{(1-\tilde t)^2},
\]
whose right-hand side increases strictly from zero to infinity as $\tilde t$ runs from $-1$ to $1$. There is therefore exactly one solution for each $\lambda>0$. Solving gives $\tilde t$ in \eqref{eq:public-cost-thresholds}.

Let $h=\rho^H(\tilde t)$ and $\ell=\rho^L(\tilde t)$. Substituting the cutoff equation, gross investigation and refusal payoffs are
\[
\frac{G h^2-L\ell^2}{2}=\frac{G(1-\tilde t)^2(3+\tilde t)}{16},
\qquad
\frac{G h-L\ell}{2}=-\frac{G\tilde t(3+\tilde t)}4>0.
\]
Their difference is $c_S$ in \eqref{eq:public-cost-thresholds}, so simultaneous scrutiny is feasible exactly when $c\le c_S$. Two comparisons complete the proof.

First, $0<c_S<c_C$: simultaneous scrutiny ceases to be feasible at a lower cost than one investigation. For $\lambda\in[3/2,2]$, the common cutoff satisfies $-1/4<\tilde t<-1/10$, so
\[
0<c_S/G<\frac{2349}{16000}<\frac16\le c_C/G.
\]
These bounds establish a nonempty intermediate cost region in which one investigation remains feasible but simultaneous scrutiny does not.

Second, whenever simultaneous scrutiny is feasible, it implements strictly more often than one investigation. The difference in implementation probabilities is
\[
\underbrace{\frac{h^2+\ell^2}{2}}_{\text{simultaneous scrutiny}}
-
\underbrace{\frac1{1+\lambda}}_{\text{one investigation}}
=\frac{(1-\tilde t)^2(1+\tilde t)(\tilde t^3+2\tilde t^2+7\tilde t+2)}
{16(\tilde t^2+\tilde t+2)}>0.
\]
To verify the positive sign, all factors outside the cubic are positive. The cubic $\tilde t^3+2\tilde t^2+7\tilde t+2$ is increasing on the relevant interval and equals $23/64>0$ at its lower bound $-1/4$.

Proposition~\ref{prop:public-screening} reduces the sponsor's choice to these alternatives. For $c\le c_S$, simultaneous scrutiny is feasible and gives the sponsor a strictly higher implementation probability. For $c_S<c\le c_C$, a cascade and simultaneous voting with one investigator are equally optimal for the sponsor. For $c>c_C$, neither investigation arrangement is feasible and implementation is impossible. At either cost threshold, indifference is resolved in favour of the prescribed investigation.
\end{proof}

\section{Bayesian audience updating}\label{app:bayesian-audience}

\begin{proof}[Proof of Proposition~\ref{prop:bayesian-audience}]
\textbf{Uninformed approval:} at the neutral prior, simultaneous members face zero public incentive. A prescribed uninformed first approval occurs with probability one in either state, so it also leaves public belief at $1/2$. The investigator has the same material belief, cutoff and refusal option as under simultaneous voting with an uninformed approver. That approver anticipates the same informed rule. Thus both feasibility and implementation coincide.

\textbf{The better cascade:} a cascade leader still uses $t_i$, earns $I_i(1/2)$, and implements with probability $Q_i$. After approval, Bayes' rule gives the audience $\mu_i^+$ and public incentive $\beta_j^R(h_i^+)=\kappa_j(2\mu_i^+-1)$. Following hidden refusal and approval, this public history remains on path, while the follower observes the refusal and retains material belief $1/2$. Define $\mathcal C_j^R$ by \eqref{eq:public-continuation-menu}, replacing $\mu_0$ by $1/2$ and $\beta_j^1$ by this $\beta_j^R(h_i^+)$. Her final cutoff solves $w_j(\pi_j(x;1/2))+\beta_j^R(h_i^+)\ge0$, and
\[
D_i^R=\min_{\alpha\in\mathcal C_j^R}\max\{V_i(1/2;s(\alpha)),0\}.
\]
The same finite-menu construction imposes acquisition incentives and no-abandonment. The two stated inequalities are therefore necessary and sufficient for the favourable-first cascade. When they hold, the audience's belief is generated by precisely that equilibrium cutoff, so there is no additional consistency condition left unchecked. The strict benchmark ranking $Q_1>Q_2$ proved in Appendix~\ref{app:better-cascade} gives the iff improvement statement.

\textbf{The cost regions:} retain the corollary's signal technology and identical material preferences. I first exclude sequential investigation by both members. An always-rejecting investigator can refuse and reject, saving $c$. An always-approving final investigator can likewise refuse and approve. If the first investigator has an interior cutoff $s_i$, her approval is good news. Both the higher material belief and the nonnegative public incentive weakly lower the final member's cutoff relative to the sole-investigator benchmark:
\[
s_j\le t=\frac{\lambda-1}{\lambda+1}.
\]
The first member's zero-public-incentive voting condition then gives
\[
\frac{1+s_i}{1-s_i}
=\lambda\frac{1-s_j}{3+s_j}
\ge\frac{\lambda}{2\lambda+1}.
\]
Consequently $s_i\ge-(\lambda+1)/(3\lambda+1)$ and
\[
2\mu^+(s_i)-1=\frac{1+s_i}{2}\ge\frac{\lambda}{3\lambda+1}.
\]
Under $\kappa_j\ge G+3L=G(3\lambda+1)$, this implies $\beta_j^R\ge L$. The final member would approve at every material posterior and save the investigation cost, a contradiction.

An always-approving first investigator cannot sustain an additional equilibrium. Her approval conveys no information, so the final member faces material and public belief $1/2$, both on path and after hidden refusal followed by approval. The latter cannot rubber stamp because $w_j(1/2)<0$. Her prescribed investigation is therefore also the only viable continuation after refusal, with the same cutoff. No-abandonment requires that continuation. The first member can then save $c$ without changing implementation. This excludes the remaining boundary case.

In a cascade, the initial cutoff is $t$, giving
\[
\beta_j^R=\kappa_j\frac{1+t}{2}
=\kappa_j\frac{\lambda}{1+\lambda}\ge L.
\]
The follower therefore approves both on path and after refusal, where the public retains the same inference. The leader's best refusal payoff is zero, and investigation yields $c_C-c$. Cascades are feasible exactly when $c\le c_C$. By the first part, simultaneous one-investigator voting and collecting the uninformed approval first retain their benchmark incentives: investigation gives $c_C-c$ and the uninformed approval gives $c_C>0$. Two uninformed approvals cannot start, since the initial public incentive is zero and prior material payoffs are negative.

Simultaneous scrutiny retains the unique benchmark pair, is feasible exactly when $c\le c_S$, and gives a strictly higher probability, by Appendix~\ref{app:screening}. All admissible routes have now been checked, proving the stated cost regions and the additional tie among one-investigator arrangements.
\end{proof}

\section{Larger committees}\label{app:larger-committees}

\begin{proof}[Proof of Proposition~\ref{prop:larger-cascade}]
When the leader investigates, every on-path follower approves for certain. The leader therefore uses her benchmark sole-investigator cutoff $t_i$, earns $I_i(1/2)$ and approves with probability $Q_i$. Her informed approval gives every follower material belief $\mu_i^+$. A follower in position $r$ observes exactly $r$ approvals and is willing to join precisely when $d_{ij}\le r$.

For necessity, suppose some follower order is feasible. Its first $r$ positions contain $r$ members whose requirements are all at most $r$, so the $r$th-smallest requirement must satisfy $d_{i(r)}\le r$. For sufficiency, suppose these inequalities hold. Assigning followers in weakly increasing order of $d_{ij}$ then makes every prescribed approval optimal.

It remains to check the leader's investigation incentive. In any equilibrium supporting the cascade, refusal followed by approval leads to some admissible continuation $\gamma\in\Gamma_{-i}$ and gives the leader $R_i^P(\gamma)$. She can instead reject and obtain zero. Investigation therefore requires the second condition in \eqref{eq:larger-cascade-conditions}. Conversely, suppose that condition holds for some $\gamma\in\Gamma_{-i}$. Use this continuation after refusal, withhold evidence from the on-path followers and approach them in increasing order of $d_{ij}$. Every prescribed action is then optimal and the continuation respects no-abandonment. This completes both directions. A feasible cascade led by $i$ implements exactly when she approves, so comparing the resulting $Q_i$ establishes the final statement.
\end{proof}

\begin{proof}[Proof of Proposition~\ref{prop:frontload-scrutiny}]
For audience $N$, consider a round reached after $k\ge1$ approvals. The fixed-$q$ belief increases with $k$, so
\[
\beta_i^k\ge\beta_i^1=\kappa_i(2q-1)\ge L-a_i.
\]
For any signal and any continuation, the material payoff from approval relative to rejection is bounded below by $-(L-a_i)$. Approval is therefore optimal regardless of the signal.

Work backwards from the last round on a positive-implementation path. Its members can refuse evidence and cast the same approvals, saving $c$. Suppose no member investigates after some later round. A member in the preceding round also approves for every signal, while all subsequent approvals remain available after an uninformed approval. Recursive no-abandonment requires the sponsor to preserve that viable continuation. Refusing evidence therefore leaves implementation unchanged and saves $c$. Backward induction excludes investigation from every round following the first.
\end{proof}

\begin{proof}[Proof of Proposition~\ref{prop:optimal-protected-block}]
Proposition~\ref{prop:frontload-scrutiny} confines all investigation to the first round. Since $\lambda>1$, an uninformed member facing no earlier approval has material payoff $(G-L)/2<0$, so positive implementation requires at least one first-round investigator. Any uninformed first-round approvals can be moved after the investigators without changing implementation: they are certain on the proposed path, and after the investigators approve the pressure bound makes them optimal. Every positive-implementation procedure is therefore outcome-equivalent to a block of $m\ge1$ simultaneous investigators followed by uninformed approvals.

Costly investigators in this block must use interior voting rules. An unconditional investigator could refuse evidence and cast the same vote without changing the other simultaneous actions. If their cutoffs are $(t_1,\ldots,t_m)$, member $i$'s indifference condition is
\[
Gf^H(t_i)\prod_{j\ne i}\rho^H(t_j)
=Lf^L(t_i)\prod_{j\ne i}\rho^L(t_j).
\]
For the linear technology, divide the conditions for members $i$ and $j$. Using
\[
\frac{f^H(t)}{f^L(t)}=\frac{1+t}{1-t},
\qquad
\frac{\rho^H(t)}{\rho^L(t)}=\frac{3+t}{1-t},
\]
gives
\[
\frac{1+t_i}{3+t_i}=\frac{1+t_j}{3+t_j}.
\]
This ratio is strictly increasing, so every investigator uses the common cutoff $t^{(m)}$. Substitution gives \eqref{eq:m-investigator-cutoff}. Its left side increases continuously from zero to infinity on $(-1,1)$, establishing a unique interior solution.

The block implements in state $H$ with probability $[h^{(m)}]^m$ and in state $L$ with probability $[\ell^{(m)}]^m$, giving \eqref{eq:m-investigator-probability}. Before paying the cost, each investigator's expected material payoff is
\[
\frac12\bigl(G[h^{(m)}]^m-L[\ell^{(m)}]^m\bigr).
\]
If she refuses, approving without evidence gives
\[
\frac12\bigl(G[h^{(m)}]^{m-1}-L[\ell^{(m)}]^{m-1}\bigr),
\]
while rejection gives zero. Refusal does not change the other investigators' simultaneous actions, and all later members still approve after the first-round endorsements. Investigation is therefore optimal exactly when $c\le c^{(m)}$ in \eqref{eq:m-investigator-cost}. When this holds, the block followed by uninformed approvals is feasible. When it fails, no block of that size can be sustained. Comparing \eqref{eq:m-investigator-probability} across the feasible block sizes proves \eqref{eq:optimal-protected-block}.
\end{proof}

\begin{proof}[Proof of Corollary~\ref{cor:larger-protected-scrutiny}]
A fully sequential procedure has only one member in its first round. Proposition~\ref{prop:frontload-scrutiny} therefore limits it to one investigator, giving at most $Q^{(1)}$. For $m=2$, equations \eqref{eq:m-investigator-cutoff}--\eqref{eq:m-investigator-cost} coincide with the simultaneous-scrutiny cutoff and threshold in Appendix~\ref{app:screening}, so $c^{(2)}=c_S$. That appendix also proves $Q^{(2)}>Q^{(1)}$ for $\lambda\in[3/2,2]$. Hence $c\le c^{(2)}$ makes two simultaneous investigations feasible and strictly better than every fully sequential procedure. The remaining $n-2$ members approve without evidence under the strong-pressure bound.
\end{proof}

\newpage
\bibliographystyle{apalike}
\bibliography{references}
\label{main-paper-last-page}

\clearpage
\setcounter{page}{1}
\renewcommand{\thepage}{S\arabic{page}}
\setcounter{section}{0}
\renewcommand{\thesection}{S.\arabic{section}}
\renewcommand{\theHsection}{supp.\arabic{section}}
\setcounter{equation}{0}
\renewcommand{\theequation}{S.\arabic{equation}}
\renewcommand{\theHequation}{supp.\arabic{equation}}
\setcounter{proposition}{0}
\renewcommand{\theproposition}{S\arabic{proposition}}
\renewcommand{\theHproposition}{supp.\arabic{proposition}}
\setcounter{corollary}{0}
\renewcommand{\thecorollary}{S\arabic{corollary}}
\renewcommand{\theHcorollary}{supp.\arabic{corollary}}
\begin{center}
{\Large Supplemental Appendix}\\[4pt]
Optimal Bandwagons: Consensus Building with Public Pressure
\end{center}
\section{The final voter's investigation region}\label{supp:investigation-region}

This supplement gives additional comparisons that are not needed for the two main results. The first describes where evidence is valuable in the benchmark. Write $A=G+a_i>0$, $B=L-a_i>0$ and $r_i=B/(A+B)$. The gross gain from information over the better uninformed action is
\[
\begin{aligned}
h_i(\mu)&=I_i(\mu)+c-\max\{w_i(\mu),0\}\\
&=\begin{cases}
\displaystyle\int[\mu Af_i^H(x)-(1-\mu)Bf_i^L(x)]_+\,dx,&\mu\le r_i,\\[4pt]
\displaystyle\int[(1-\mu)Bf_i^L(x)-\mu Af_i^H(x)]_+\,dx,&\mu\ge r_i.
\end{cases}
\end{aligned}
\]
Below $r_i$, information permits approval instead of rejection. Above it, information permits rejection instead of approval, using $z_+-z=(-z)_+$. These expressions are continuous, increasing towards $r_i$ and decreasing afterwards, strictly wherever positive. Also $h_i(0)=h_i(1)=0$.

Evidence is therefore most valuable at $r_i$, where the member is indifferent between approving and rejecting without investigation. Comparing this gain with the cost gives the beliefs at which she investigates: $h_i(\mu)\ge c$. If $h_i(r_i)>c$, there are unique endpoints $\ell_i<r_i<u_i$ and the investigation region is $[\ell_i,u_i]$, with $I_i(\ell_i)=0$ and $I_i(u_i)=w_i(u_i)$. At the lower endpoint, investigation ties with rejection. At the upper endpoint, it ties with uninformed approval. If $h_i(r_i)=c$, the region is $\{r_i\}$. If $h_i(r_i)<c$, investigation is never worthwhile.

\section{Ordering with one investigator}\label{supp:ordering}

The main text compares all routes through Table~\ref{tab:public-routes}. Within the one-investigator class, additional simplifications distinguish the benchmark from public pressure.

\subsection{Without public-evaluation concerns}

For any sole investigator $i$ with $Q_i>0$, Bayes' rule gives
\begin{equation}\label{eq:one-investigator-approval}
Q_iw_j(\mu_i^+(t_i))
=\mu_0\rho_i^H(t_i)(G+a_j)-(1-\mu_0)\rho_i^L(t_i)(L-a_j)
=V_j(\mu_0;t_i).
\end{equation}
The uninformed member's approval conditions therefore coincide across timings. A cascade through $i$ requires $I_i(\mu_0)\ge D_i$. Collecting $j$'s uninformed approval first requires $I_i(\mu_0)\ge\max\{w_i(\mu_0),0\}$, as does simultaneous voting with only $i$ investigating. All three give $Q_i$.

\begin{proposition}[Optimal one-investigator ordering in the benchmark]\label{prop:one-investigator}
Fix $i$ with $Q_i>0$ and $w_j(\mu_i^+(t_i))\ge0$. A one-investigator procedure through $i$ is feasible exactly when
\[
I_i(\mu_0)\ge\min\{D_i,\max\{w_i(\mu_0),0\}\}.
\]
Whenever feasible, the following arrangements are weakly optimal for this investigator:
\begin{enumerate}
\item If $D_i\le\max\{w_i(\mu_0),0\}$, use the cascade.
\item Otherwise, collect the uninformed approval first or use simultaneous voting.
\end{enumerate}
\end{proposition}
\begin{proof}
The common approval condition follows from \eqref{eq:one-investigator-approval}. Table~\ref{tab:public-routes}, with public incentives zero, gives the stated acquisition constraints. Choosing the smaller outside option ensures feasibility whenever any ordering is feasible, and all give the same implementation probability.
\end{proof}

Order matters because it changes what $i$ can obtain by refusing to investigate. Going first, she can refuse and approve, leaving $j$ to decide whether the project proceeds. Her best refusal payoff is $D_i$. Going last, she must choose between implementation and rejection without further evidence. If $w_i(\mu_0)\le0$, rejection gives her zero, making investigation weakly easier to induce last. If $w_i(\mu_0)>0$, she can instead obtain that payoff by approving immediately. Leaving the decision to $j$ may raise or lower her payoff, depending on which projects $j$ rejects. Neither order then generally makes refusal less attractive.

\subsection{With public pressure}

Let $t_i^{P,k}$ be the sole-investigator cutoff at public history $k$ and $Q_i^{P,k}$ its ex ante approval probability. An uninformed first approval leaves the investigator's material belief unchanged, but raises her public incentive from $\beta_i^0$ to $\beta_i^1$. Hence
\[
Q_i^{P,1}-Q_i^{P,0}
=\Pr_{\mu_0}(t_i^{P,1}\le x_i<t_i^{P,0})\ge0.
\]
The cascade and simultaneous route both give $Q_i^{P,0}$ when feasible, whereas investigating last gives $Q_i^{P,1}$.

\begin{proposition}[Optimal one-investigator ordering under public pressure]\label{prop:public-one-investigator}
Fix $i$ with $\kappa_i>0$ and densities positive and continuous on the interior of a common interval support. Among feasible one-investigator routes through $i$:
\begin{enumerate}
\item If collecting the uninformed approval first satisfies its two conditions in Table~\ref{tab:public-routes}, it gives $Q_i^{P,1}>Q_i^{P,0}$ and is strictly preferred to either other arrangement.
\item Otherwise, use the cascade or simultaneous voting, whichever satisfies its conditions. Both give $Q_i^{P,0}$ and tie if both are feasible.
\end{enumerate}
\end{proposition}
\begin{proof}
Feasible final investigation at $c>0$ requires both approval and rejection to occur with positive probability: an unconditional voter would save the cost by refusing. Thus $t_i^{P,1}$ is interior. Continuity gives $w_i(\pi_i(t_i^{P,1};\mu_0))+\beta_i^1=0$. Since $\beta_i^1>\beta_i^0$, the approval payoff with $\beta_i^0$ is strictly negative there and on an interval immediately above. Positive densities make the probability difference strictly positive. The table gives necessary and sufficient feasibility for all three routes, which exhaust the possibilities.
\end{proof}

Collecting the uninformed approval first therefore gives the sponsor the highest implementation probability when feasible, but obtaining that approval can be harder. At the neutral prior, $j$'s approval condition is weakly most demanding when she goes first and least demanding in a cascade. Approving first requires $V_j(1/2;t_i^{P,1})\ge0$. Under simultaneous voting, $i$ uses the higher cutoff $t_i^{P,0}$, so implementation occurs only on more favourable signals. By MLR, if $j$ is willing to approve with the lower cutoff, she remains willing with the higher one. Simultaneous approval requires $V_j(1/2;t_i^{P,0})\ge0$. When $Q_i^{P,0}>0$, this is equivalent to $w_j(\mu_i^+)\ge0$: the cascade's approval condition without its additional public incentive. Thus willingness to approve first implies willingness to approve simultaneously, which in turn implies willingness to follow $i$'s endorsement.

Securing $j$'s consent does not ensure that $i$ will investigate. Going first, $i$ may prefer to refuse and leave scrutiny to $j$. Going last, pressure from $j$'s approval may instead make her prefer to approve without paying for evidence. The table checks both possibilities. If both members willingly rubber-stamp, the sponsor achieves implementation with certainty, even though investigation disappears.

\section{Nearby common priors}\label{supp:nearby-priors}

The two public-pressure effects survive small departures from the neutral prior in the cases considered below. Members and the audience continue to share the same prior, denoted $m$, while $q$ and all other parameters remain unchanged. A change in $m$ now affects the public incentive before any endorsement as well as after one. Both incentives are continuous in $m$ by \eqref{eq:naive}. The argument verifies that the relevant refusal continuations remain feasible, members follow the prescribed procedures and the sponsor's ranking is preserved.

\begin{proof}
\textit{Better cascade:} consider Example~\ref{ex:better-cascade}, setting $\kappa_1=\kappa_2=6$ under public pressure. With the linear signal technology, a sole investigator's payoff from approval increases with her signal and crosses zero at an interior cutoff. Small changes in the prior therefore change her cutoff and expected payoffs continuously.

At $m=1/2$, the favourable-first cascade fails without pressure because the follower's approval payoff is $-1/10$. The sceptical-first cascade is feasible: its follower's approval payoff is $4/5$ and its leader's investigation payoff is $3/250>0$. If that leader refuses and approves, the favourable member strictly prefers to investigate. Leaving the decision to her gives the leader payoff $-1/25$, so the leader's best refusal option is rejection. With pressure, either follower strictly prefers rubber stamping even at the worst posterior. Each leader then prefers rejection to uninformed approval, but earns a strictly positive payoff from investigating. None of these comparisons is an indifference, so they continue to hold for sufficiently small changes in the prior. The same continuations remain feasible, as do the two cascades under pressure. The favourable-first cascade also retains its strict implementation advantage: at the neutral prior it gives $0.40$, compared with $0.16$ for the sceptical-first cascade, with or without pressure.

\textit{Simultaneous scrutiny:} take the technology and preferences of Corollary~\ref{cor:public-cost-regions}, with common $\kappa$, $\kappa(2q-1)>L$ and $0<c<c_S$. We first need to show that the equilibrium cutoff adjusts continuously to the prior. Let $h(t)=(1-t)(3+t)/4$ and $\ell(t)=(1-t)^2/4$ be the other member's approval probabilities when she uses cutoff $t$, and let $b(m)=\kappa(2m-1)$. For both members to use $t$, each must be indifferent between approving and rejecting at that signal:
\[
\pi(t;m)Gh(t)-[1-\pi(t;m)]L\ell(t)+b(m)=0.
\]
Bayes' rule gives $\pi(t;m)=m(1+t)/[1+(2m-1)t]$. Multiplying by its positive denominator gives the equivalent cutoff equation
\[
F(m,t):=m(1+t)Gh(t)-(1-m)(1-t)L\ell(t)
       +b(m)[1+(2m-1)t]=0.
\]
Since the derivative of this expression is positive at the neutral-prior solution,
\[
F_t(1/2,\tilde t)
=\frac{G(1-\tilde t)}4[2+\tilde t+(L/G)(1-\tilde t)]>0,
\]
the implicit function theorem gives an interior solution $t(m)$ that changes continuously with the prior. When the other member uses \(t(m)\), a member is indifferent between approving and rejecting at signal \(t(m)\). Higher signals give her a higher posterior and make approval preferable, whereas lower signals make rejection preferable. Thus both members optimally use the cutoff \(t(m)\). At $m=1/2$, each member prefers investigating to refusing by $c_S-c>0$. That strict preference persists for nearby priors.

The alternative procedures remain less attractive to the sponsor. The strict pressure bound ensures that a final sequential voter still rubber stamps, including after refusal, while the first member's uninformed approval payoff remains negative. Every sequential implementation must therefore still be a cascade. A simultaneous sole investigator uses the same cutoff as a cascade leader, and two rubber stamps remain infeasible. The implementation probabilities change continuously, preserving simultaneous scrutiny's strict advantage over all these alternatives. The feasibility and existence results in Appendices~\ref{app:feasibility}--\ref{app:attainment} then imply that every optimal procedure uses simultaneous investigation by both members.

In Example~\ref{ex:screening}, the benchmark also continues to support sequential scrutiny. At the neutral prior, the first and final investigators prefer investigation to refusal by approximately $0.00567$ and $0.12914$, respectively. Following the first member's refusal, investigation is the only viable continuation and is strictly preferred. Applying the cutoff argument above with $b=0$ preserves these comparisons for nearby priors. Thus pressure continues to remove a feasible sequential procedure with two investigators.
\end{proof}

The conclusions hold on both sides of $1/2$ in these environments: the relevant refusal continuations remain feasible and small changes in the prior leave the strict incentive and probability comparisons intact. The size of this interval depends on how far those comparisons are from equality, how cutoffs respond to the prior and whether the continuation menu remains unchanged. For simultaneous scrutiny, the result holds at each fixed cost $0<c<c_S$ under the strict pressure bound above. It establishes that the procedure ranking survives locally, without requiring the cost thresholds to remain unchanged. Common technology and a common $\kappa$ make the cutoff calculation simple. Allowing differences between members would require checking their two voting equations, investigation incentives and refusal continuations together.

\section{Verification of the illustrations}\label{supp:illustrations}

All three examples use \eqref{eq:linear-signals}. At prior $1/2$, the signal density is $1/2$ and the posterior is $(1+x)/2$. For $G=1,L=3/2$, a sole investigator with stake $a$ has
\begin{equation}\label{eq:example-payoffs}
w(\pi(x;1/2))=\frac{5x-1}{4}+a,
\qquad t=\frac{1-4a}{5},
\qquad g=\frac{5(1-t)^2}{16},
\end{equation}
when the cutoff is interior, where $g$ is the gross investigation payoff. State probabilities and approval posteriors follow from \eqref{eq:linear-tails}. These formulas supply the calculations below.

\subsection{Example~\ref{ex:better-cascade}}

Member 1's cutoff $1/5$ gives $(\rho^H,\rho^L)=(16/25,4/25)$, $Q_1=2/5$, $\mu_1^+=4/5$ and $I_1=1/5-1/50=9/50$. Member 2's cutoff $17/25$ gives $(184/625,16/625)$, $Q_2=4/25$, $\mu_2^+=23/25$ and $I_2=4/125-1/50=3/250$.

Without pressure, member 2 rejects after member 1's approval, since $w_2(4/5)=-1/10$. Member 1 accepts after member 2, since $w_1(23/25)=4/5$. After member 2 refuses and approves, member 1 cannot approve at the prior but willingly investigates: $I_1=9/50>0$. This continuation gives member 2
\[
V_2(1/2;1/5)=\frac12\frac{16}{25}\frac25
-\frac12\frac4{25}\frac{21}{10}=-\frac1{25}.
\]
Her best refusal payoff is zero, below $I_2$. Thus precisely the sceptical-first cascade is feasible.

With $\beta_2^1=3$, member 2's approval advantage at posterior $p$ is $5p/2+9/10>0$. She always rubber stamps, including after observed refusal, because investigation would only waste its cost. Member 1's refusal payoff is zero because $w_1(1/2)=-1/4$. Her positive $I_1$ supports the favourable-first cascade.

Expected material payoffs without pressure are $Q_2w_1(23/25)=0.128$ and $I_2=0.012$. In the favourable-first cascade they are $I_1=0.180$ and $\tfrac12(16/25)(2/5)-\tfrac12(4/25)(21/10)=-0.040$. This gives $W=0.140$ in both cases and verifies the first two rows of Table~\ref{tab:material-outcomes}.

\subsection{Example~\ref{ex:screening}}

Without pressure, prior material payoff is $-1/4$, excluding two rubber stamps. A sole investigator uses $1/5$, giving probability $0.4$ and net payoff $1/5-1/20=0.15$. The uninformed-first and simultaneous one-investigator routes are feasible because the other member's approval payoff is $1/5>0$. A cascade is infeasible: after refusal the remaining member investigates, giving the first member refusal payoff $D_i=1/5>0.15$.

For two investigators, Appendix~\ref{app:screening}'s unique interior pair is $\tilde t=7-2\sqrt{13}$. Put $h=\rho^H(\tilde t)\approx0.844410$, $\ell=\rho^L(\tilde t)\approx0.366692$. Gross investigation payoff and the simultaneous refusal payoff are
\[
\frac{h^2-\tfrac32\ell^2}{2}\approx0.255667,
\qquad \frac{h-\tfrac32\ell}{2}\approx0.147186.
\]
Net payoff $0.205667$ exceeds both the simultaneous refusal payoff and the first sequential refusal payoff $D_i=0.2$. The final sequential member has belief $\mu^+=h/(h+\ell)$. Bayes' rule gives
\[
\begin{aligned}
I_j(\mu^+)
&=\int_{\tilde t}^1
\bigl[\mu^+f^H(x)-\tfrac32(1-\mu^+)f^L(x)\bigr]\,dx-c\\
&=\frac{h^2-\tfrac32\ell^2}{h+\ell}-c\approx0.372205,
\end{aligned}
\]
exceeding immediate approval $(h-\tfrac32\ell)/(h+\ell)\approx0.243061$. Both timings are feasible and give $(h^2+\ell^2)/2\approx0.423746>0.4$.

There are no additional costly-investigation equilibria at boundary rules. Always rejecting, or always approving simultaneously or last, saves $c$ by refusal. If the first sequential investigator always approves, her vote is uninformative. The remaining member still faces the prior and is willing to investigate both on path and after refusal. Uninformed approval is unavailable, so no-abandonment requires the same investigation continuation after refusal. The first member can again save $c$. The routes already compared are therefore exhaustive.

With pressure, $\beta_i^1=2>L$, so Proposition~\ref{prop:public-screening} excludes sequential scrutiny. Cascades give $0.4$, while simultaneous scrutiny keeps the benchmark incentives and gives $0.423746$. The state implementation probabilities are $h^2\approx0.7130$ and $\ell^2\approx0.1345$. Simultaneous costs are $0.1$, yielding $W=h^2-\tfrac32\ell^2-0.1\approx0.4113$. Sequential costs without pressure are $c[1+(h+\ell)/2]\approx0.0803$, yielding $W\approx0.4311$. One investigation gives $W=0.64-\tfrac32(0.16)-0.05=0.35$.

\subsection{Example~\ref{ex:three-member}}

Member 1's cutoff $1/5$ gives $Q_1=2/5$, $\mu_1^+=4/5$ and $I_1=1/5-1/200=39/200$. Member 2 has approval payoff $w_2(4/5)+1/2=1$. Member 3's material payoff is $-3/10$, while $\beta_3^A=1/4$ and $\beta_3^N=2/5$. Her approval advantages are therefore $-1/20$ under $A$ and $1/10$ under $N$.

After member 1 refuses under $N$, withhold evidence from member 2 and offer it to member 3. Her informed approval payoff is $(25x-13)/20$, so $s=13/25$ and $(p_H,p_L)=(264/625,36/625)$. Her acquisition payoff is
\[
\int_{13/25}^1\frac{25x-13}{20}\frac12\,dx-\frac1{200}
=\frac9{125}-\frac1{200}=\frac{67}{1000}>0.
\]
Uninformed approval gives $-13/20$, so rejection is the best refusal choice. Member 2 anticipates that investigation and earns $V_2(1/2;s)+1/2=21/125+1/2>0$ from approval. This is a viable continuation satisfying no-abandonment. Member 1's refusal payoff is $21/125=0.168$, strictly below $39/200=0.195$. Every prescribed action is therefore optimal under $N$.

For a sceptical-first cascade, \eqref{eq:example-payoffs} gives $t_3=21/25$, tails $(96/625,4/625)$, $Q_3=2/25$, $\mu_3^+=24/25$, and $I_3=1/125-1/200=3/1000>0$. Both favourable followers have material approval payoff $9/10$ and nonnegative public incentives. After refusal, withhold their evidence again. At material belief $1/2$ they each have payoff at least $-1/4+1/2>0$ and rubber stamp. Member 3's material payoff from refusing and approving is $-21/20$, so her best refusal payoff is zero. This supports both sceptical-first orders under either audience.

Under $A$, member 3 rejects a favourable member's endorsement in either follower position, excluding all four favourable-first orders. Under $N$, she rejects in second position but accepts in third. Symmetry supports both $1\to2\to3$ and $2\to1\to3$. Thus the best of all six cascades gives $2/25$ under $A$ and $2/5$ under $N$.

\label{supplement-last-page}
\end{document}